\documentclass[acmsmall,nonacm]{acmart}

\AtBeginDocument{
  }

\setcopyright{cc}
\setcctype{by}
\acmJournal{PACMMOD}
\acmYear{2027}
\acmVolume{5}
\acmNumber{1 (SIGMOD)}
\acmArticle{24}
\acmMonth{2}
\acmDOI{10.1145/3875376}

\newcommand{\projecturl}{\url{https://ashwincolaco.github.io/farsight/}}

\newcommand{\appref}[2]{\ref{#1}}

\makeatletter
\@ifundefined{KV@Gin@artifact}{\define@key{Gin}{artifact}[]{}}{}
\makeatother

\usepackage{tikz}
\usepackage{forest}
\usetikzlibrary{arrows.meta,positioning,calc}
\tikzset{
  op/.style   ={draw, rounded corners, fill=gray!6, inner sep=3pt},
  scan/.style ={draw, rounded corners, fill=blue!6, inner sep=2pt},
  vv/.style   ={densely dashed}, %
}

\usepackage{forest}
\forestset{
  qtree/.style={
    for tree={
      math content,
      align=center,
      s sep=3mm,
      l sep=5mm,
      edge={-Stealth}
    }
  }
}

\usepackage{amsmath,amssymb} %

\usepackage{lipsum}
\usepackage{setspace}
\usepackage{verbatim}
\usepackage{comment}
\usepackage{blindtext}

\usepackage{amsfonts}       %
\usepackage{amsthm}         %
\usepackage{amsmath}        %
\usepackage{mathtools}      %
\usepackage{nicefrac}       %
\usepackage{stmaryrd}       %
\usepackage{mathrsfs}       %
\usepackage{etoolbox}       %

\usepackage{wrapfig}

\usepackage{array}
\usepackage{booktabs}       %
\usepackage{multirow}       %
\renewcommand{\arraystretch}{0.8} %

\usepackage{microtype}

\usepackage{enumerate}
\usepackage{enumitem} %

\usepackage{enumitem}

\usepackage{graphicx}   %
\usepackage{caption}    %
\usepackage{subcaption} %
\usepackage{float}      %

\usepackage{url}

\usepackage{algorithm}
\usepackage{algpseudocodex} %
\usepackage{listings}
\usepackage{siunitx}

\usepackage{tikz}
\usetikzlibrary{decorations.text,calc,arrows.meta,backgrounds,shapes,arrows,patterns}
\usepackage{pgfplots}
\pgfplotsset{compat=1.18}

\usepackage{xcolor}
\usepackage{color}  %
\definecolor{darkgreen}{rgb}{0.0, 0.5, 0.0}

\definecolor{sqlkw}{HTML}{7C3AED} %
\definecolor{sqlcomment}{rgb}{0.45,0.45,0.45}
\lstdefinelanguage{SQL}{
  morekeywords={SELECT,FROM,WHERE,JOIN,ON,AND,OR,NOT,IN,EXISTS,GROUP,BY,
    HAVING,ORDER,ASC,DESC,LIMIT,DISTINCT,CASE,WHEN,THEN,ELSE,END,
    SUM,COUNT,MAX,MIN,AVG,UPDATE,SET,INSERT,INTO,VALUES,AS,UNION},
  sensitive=true,
  morecomment=[l]{--},
  keywordstyle=\color{sqlkw}\bfseries,
  commentstyle=\color{sqlcomment}\itshape,
}

\usepackage{pifont}   %
\usepackage{csquotes} %
\usepackage{eurosym}  %
\usepackage{balance}  %

\theoremstyle{definition}

\newcommand{\nf}{\mathcal{N}}
\newcommand{\NULL}{\texttt{NULL}}

\newcommand{\system}{\texttt{Farsight}}

\usepackage{forest}
\usepackage{graphicx}

\usepackage{etoolbox}
\AtBeginEnvironment{algorithmic}{\footnotesize}

\usepackage{xcolor}

\begin{document}

\title{Farsight: A Database-Native Framework for LLM-Backed Query Processing}
\titlenote{Extended version, with Appendices A to D, of the article in Proc.\ ACM Manag.\ Data 5, 1 (SIGMOD), Article 24 (February 2027), \url{https://doi.org/10.1145/3875376}.}

\author{Ashwin Gerard Colaco}
\orcid{0000-0002-7370-2148}
\correspondingauthor
\email{acolaco@uci.edu}
\affiliation{
  \institution{University of California, Irvine}
  \city{Irvine}
  \state{California}
  \country{USA}}

\author{Sarvesh Pandey}
\orcid{0000-0002-3014-9792}
\email{sarvesh1@uci.edu}
\affiliation{
  \institution{University of California, Irvine}
  \city{Irvine}
  \state{California}
  \country{USA}}

\author{Vishal Chakraborty}
\orcid{0000-0002-0997-4149}
\email{vchakrab@uci.edu}
\affiliation{
  \institution{University of California, Irvine}
  \city{Irvine}
  \state{California}
  \country{USA}}

\author{Sharad Mehrotra}
\orcid{0000-0003-1667-5435}
\email{sharad@ics.uci.edu}
\affiliation{
  \institution{University of California, Irvine}
  \city{Irvine}
  \state{California}
  \country{USA}}

\renewcommand{\shortauthors}{Ashwin Gerard Colaco et al.}

\begin{abstract}
Large language and vision models now let analysts pose cross-media queries over
relational data such as ``list the distinct outcomes across a corpus of dialogues'', ``join
reviews of opposite sentiment'', or ``flag pricey products whose photo shows a defect''.
Existing systems contribute two things at once: a language of \emph{semantic
operators} (\texttt{sem\_filter}, \texttt{sem\_map}, \texttt{sem\_join}) for asking
such questions, and a custom engine that runs them cheaply. We keep the operators but
change the engine. Each operator's output becomes a \emph{virtual column}, declared
in one statement with a domain and an enrichment function; its entries, or \emph{cells}, are filled on demand by an LLM, an ML model, or an external
API, and the analyst's query is plain SQL. \system\ realizes this as middleware over an
unmodified SQL engine. For every virtual column a query references, it synthesizes
a \emph{probe query}, ordinary SQL that the database's own optimizer plans and runs,
returning the cells whose value can still change the answer; it enriches them in an iterative loop and re-probes until none remain.
Relational structure often settles an answer while leaving most cells uncomputed, e.g., a \texttt{DISTINCT} over 361{,}822 dialogues resolves in 192 model calls. \system\ is \emph{lossless}: as long as every model output lies in its column's declared domain, the answer is identical to running the model on every cell the query touches, at a fraction of the calls.
Enriched cells persist as ordinary data, so later queries reuse them.
\end{abstract}

\ccsdesc[500]{Information systems~Query optimization}
\ccsdesc[300]{Information systems~Online analytical processing engines}
\ccsdesc[300]{Computing methodologies~Natural language processing}

\keywords{virtual attributes, semantic operators, LLM-backed query processing,
  query optimization, semi-join reduction}

\received{17 July 2026}
\received[revised]{19 November 2026}
\received[accepted]{12 December 2026}

\maketitle

\section{Introduction}
\label{sec:intro}

\begin{figure*}[t]
\centering
\includegraphics[width=\textwidth]{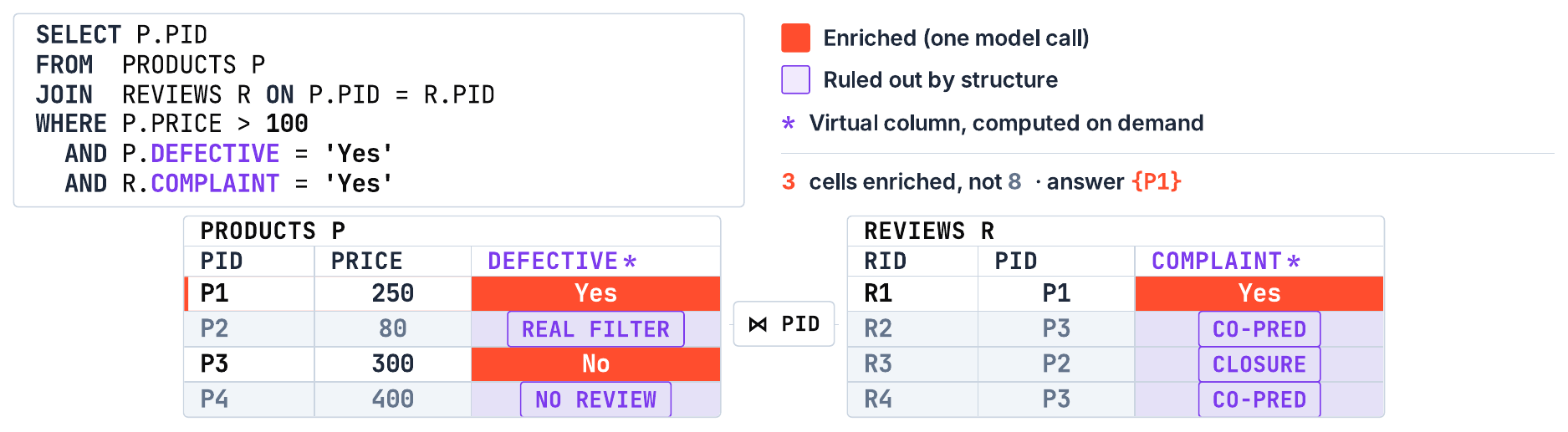}
\caption{The running example: pricey products whose image shows a defect and that drew a complaint review. With its first batch spent on \texttt{DEFECTIVE}, \system{} makes 3 model calls where naive enrichment makes 8. Labels give the reason a cell is never computed: a real filter, no join partner, another virtual predicate already failing (co-pred), or the join reaching a rejected row (closure). Section~\ref{sec:nf-closure} derives each.}
\Description{A SQL query over PRODUCTS and REVIEWS with its two tables. The virtual columns DEFECTIVE and COMPLAINT have eight cells. Three are enriched: P1 (Yes), P3 (No), and R1 (Yes). The other five are ruled out: P2 by the real price filter, P4 because it has no review, R2 and R4 by the co-predicate, and R3 by the join closure. The answer is P1.}
\label{fig:teaser}
\end{figure*}

Large language and vision models let analysts ask questions of data that ordinary SQL cannot answer, because the information is in unstructured content. Whether a support conversation ended as resolved, escalated, or abandoned is not a stored column; it is buried in the transcript, and SQL has no operator that reads a transcript.
The same is true of asking which of a movie's reviews disagree in sentiment, or which products in a catalog look defective in their photo and also drew a written complaint: each needs a model to read text or an image and turn it into a value the query can use.
That model call is the expensive part, so the cost of the whole query is essentially the number of model calls it makes.

\looseness=-1 Recent systems make such questions easy to specify, and in doing so they contribute two separate things. The first is a small set of \emph{semantic operators} the analyst writes alongside ordinary query syntax (Table~\ref{tab:operators}). A \texttt{sem\_filter} keeps the rows that match a description, like \emph{``is this review a complaint?''}; a \texttt{sem\_map} computes a new field for each row, like \emph{``what color is this product?''}; a \texttt{sem\_join} matches rows across two tables by a stated relationship, like \emph{``does this CPU fit this motherboard?''}. LOTUS~\cite{patel2024lotus}, Palimpzest~\cite{liu2025palimpzest}, DocETL~\cite{shankar2024docetl}, ThalamusDB~\cite{jo2024thalamusdb}, and iPDB~\cite{kumarasinghe2026ipdb} each offer a set of these. With them, the analyst describes what she wants and the system makes the model calls. The second is the machinery that runs those operators without spending more on the model than necessary (Table~\ref{tab:operators}).
\begin{table*}[t]
\centering
\caption{The semantic operators and how existing systems run each cheaply; \system{} turns each operator's enrichment function into a virtual column. For \texttt{sem\_agg}, \system{} prunes \texttt{HAVING} over \texttt{MAX}, \texttt{MIN}, and \texttt{SUM} of a per-row value (a count is a \texttt{SUM} over a 0/1 attribute); a free-text summary of a whole group is a relation-valued attribute, which it does not support.}
\label{tab:operators}
\footnotesize\setlength{\tabcolsep}{4pt}\setlength{\extrarowheight}{2pt}
\begin{tabular}{@{}l>{\raggedright\arraybackslash}p{0.23\textwidth}>{\raggedright\arraybackslash}p{0.30\textwidth}>{\raggedright\arraybackslash}p{0.27\textwidth}@{}}
\toprule
Operator & What it does & Enrichment function it calls & How existing systems run it cheaply \\
\midrule
\texttt{sem\_filter} & keep rows matching a description & a per-row yes/no classifier & try a cheap model first, reorder tests \\
\texttt{sem\_map} & compute a field per row & a per-row field extractor & synthesize code, use a cheap model \\
\texttt{sem\_join} & match rows across two tables & a per-row property per side if separable, else a per-pair test & skip unlikely pairs \\
\texttt{sem\_agg} & summarize a group of rows & a per-row value in a bounded domain, then aggregate & summarize in stages \\
\texttt{sem\_topk} & rank rows by a criterion & a per-row scorer & compare rows pairwise \\
\texttt{predict} & call a model inside a query & the model itself & deduplicate and batch calls \\
\bottomrule
\end{tabular}
\end{table*}

These systems do cut the number of model calls, but they share a limitation: the model call sits inside an operator the database cannot see into, so savings that come from reasoning over the whole query, rather than one model call at a time, are missed. If a cheap price filter has already thrown a product out, the model still runs on it unless the system was specifically built to apply that filter first. A value the model computed for one query is thrown away instead of kept for the next. And when a query only asks whether \emph{any} review in a group is angry, the system still scores every review, because it processes one row at a time and does not detect that the answer for that group is already determined. Each system fixes some of these cases, but every fix is another special rule, and most of them lower the price of a single model call rather than avoiding calls altogether.

We take a different route, which we call \system{}: we keep the operators but change how the system carries them out. Where a system like LOTUS treats the data as a collection of objects and an operator as a stage in a pipeline, \system{} works over ordinary relational tables and makes each operator's output an extra column, a \emph{virtual column}, whose cells start out empty and are filled by a model only when needed. The analyst's query then becomes ordinary SQL over those columns, and deciding which cells the model must compute becomes SQL that the database's own query optimizer plans and runs. The savings the other systems build by hand are just what the optimizer already does to ordinary columns.

\looseness=-1 The obvious way to build such a system, handing the database a model as a plain function that it calls on every row it reads, does not save much. Instead, \system{} first writes a second, ordinary SQL query, which we call a \emph{probe}, whose result is the set of empty cells that could still change the answer. \system{} fills those in, saves them, and runs the probe again; cells that can no longer change the answer are excluded from the next probe result, and the loop repeats until the probe result is empty and the database answers the original query. The cells it fills persist in the schema as ordinary data, so the next query begins from what earlier queries already paid for.

\looseness=-1 The gain is largest when the structure of the query determines the answer after only a few model calls. Take a query for the distinct outcomes among the transcripts, where the outcome is a model-filled column. The list of distinct outcomes is complete as soon as every possible outcome has shown up once; \system{} stops after 192 model calls over 361{,}822 transcripts, while a system that runs the operator straight through reads all 361{,}822. The running example (Figure~\ref{fig:teaser}) is a typical query: pricey products whose image shows a defect and that drew a complaint, one cheap price test and two model tests. Because both model tests have to pass, a product whose image comes back not defective needs none of its reviews read. Eight candidate cells become three on the small example. On real SemBench e-commerce data, the same effect takes an eight-conjunct filter over 3{,}994 products from 31{,}952 model calls down to 4{,}787.

\looseness=-1 Joins reduce the same way when the relationship between two rows is \emph{separable}, i.e., when the value of an attribute on each side of the join can be determined independently and the join condition tested by comparing the two values. For instance, the join condition ``opposite sentiment'' is separable: the sentiment of a review can be determined on its own, and the pair test is an inequality on the two sentiments. A \texttt{sem\_join} that checks every pair of one movie's reviews for opposite sentiment calls the model on all $256 \times 255 = 65{,}280$ pairs. \system{} instead splits the join once, at declaration, into a per-review \texttt{SENTIMENT} column. The same query then reads each review once (256 calls) and forms the pairs with an ordinary join. A relationship that is not separable, such as whether two product images show the same object, cannot be split this way; \system{} falls back to evaluating it per pair, lossless but without the quadratic-to-linear saving.

\system's guarantee is \emph{losslessness}, defined over a database state, not over the model's outputs: from any state, \system{} returns exactly the answer that enriching every cell the query touches would return, only with far fewer calls. The guarantee concerns which cells \system{} computes, not the model's accuracy: if the model misclassifies a product, every system that calls the model produces the same error, and \system{} simply calls it less often. Section~\ref{sec:notation} states this guarantee and its assumptions.

\noindent\textbf{Contributions.} (1)~\textbf{Probe-query synthesis} (Section~\ref{sec:necessity-filter}): a plain-SQL probe query per virtual attribute whose answer is the cells still able to change the query's result. (2)~\textbf{Iterative minimization} (Section~\ref{sec:iterative}): an enrich-and-re-probe loop; each iteration's enrichments shrink the next probe until none remain, with a default allocator that learns only from what the loop observes. (3)~\textbf{Losslessness} (Theorem~\ref{thm:lossless}): given enrichment functions that respect their declared domains, the loop returns the same answer as filling every cell, and on a fragment of SQL (selection, joins, \texttt{HAVING} over \texttt{MAX}, \texttt{MIN}, or \texttt{SUM}, \texttt{TOP-K}, and \texttt{DISTINCT}) the probes also skip cells. (4)~\textbf{The virtual-attribute schema model} (Section~\ref{sec:farsight}): each semantic operator maps onto plain SQL over virtual columns, each declared in one statement. (5)~\textbf{Persistent materialization} (Section~\ref{sec:persistence}): enriched values are first-class schema columns that outlive the query that computed them, so later queries reuse and build on them, and updating a row or revising a function resets exactly the affected cells. (6)~\textbf{Decomposition at declaration} (Section~\ref{sec:binary}): separable binary predicates become unary virtual attributes, with a sample check at declaration that tests the split; a join that is not separable is evaluated per pair. (7)~\textbf{Middleware and evaluation} (Sections~\ref{sec:impl}, \ref{sec:experiments}): an unmodified SQL engine underneath; SemBench and further datasets on top, measured in cells, requests, tokens, dollars, and time.

\section{Data Model and Architecture}
\label{sec:farsight}

Our running example uses the e-commerce scenario of the SemBench~\cite{lao2025sembench} benchmark.

\subsection{Semantic operators over relations}
\label{sec:operators-as-attributes}

We model the data relationally, as a set of relations: \texttt{PRODUCTS} with a row per product and \texttt{REVIEWS} with a row per review, joined on the product key. Some columns are ordinary stored data (\texttt{PRICE}, the review text); others are \emph{virtual}: declared in the schema, holding the output of a semantic operator.
Each semantic operator maps to a virtual column. The \texttt{sem\_filter} \emph{``is this product defective?''} becomes a virtual column \texttt{DEFECTIVE} on \texttt{PRODUCTS}, and the operator's per-row test becomes the SQL predicate \texttt{DEFECTIVE = `Yes'}. We call the model call that fills a cell its \emph{enrichment function}. For \texttt{DEFECTIVE}, it is a vision model that reads the product's image. The other operators map the same way. A \texttt{sem\_map} (\emph{``what color is this product?''}) is a virtual column read in the \texttt{SELECT} or by a later predicate. A \texttt{sem\_join} over pairs (\emph{``do these two reviews disagree?''}) becomes a virtual column on each side plus an ordinary join when the relationship is separable. \system{} splits the join once, when it is declared (Section~\ref{sec:binary}). A \texttt{sem\_agg} or \texttt{sem\_topk} is a \texttt{GROUP BY}/\texttt{HAVING} or \texttt{ORDER BY \ldots{} LIMIT} over a virtual column. Once every operator's output is a virtual column, the analyst's whole query is a single plain SQL query $Q$ over those columns.

\paragraph{Declaration} The analyst adds a virtual column with one statement and can query it immediately:
\begin{lstlisting}[language=SQL,basicstyle=\footnotesize\ttfamily]
ALTER TABLE PRODUCTS ADD VIRTUAL DEFECTIVE
  DOMAIN ('Yes','No') ENRICH BY defect_fn;
SELECT PID FROM PRODUCTS
WHERE PRICE > 100 AND DEFECTIVE = 'Yes';
\end{lstlisting}
The \texttt{ALTER TABLE} statement adds \texttt{DEFECTIVE} with every cell missing, together with a flag column that records which of its cells have been computed. The analyst can declare a column right before the query that needs it, rather than when the schema is designed. \texttt{ENRICH BY} names the enrichment function, a callable the middleware invokes on one row. A column can also be declared without a \texttt{DOMAIN} clause, a free-text summary for example, in which case \system{} skips a cell of that column only when the query's other predicates reject its row. In the prototype the declaration is one middleware call, which also registers \texttt{defect\_fn}.

\subsection{Virtual attributes and losslessness}
\label{sec:notation}

Formally, a relation $R$ has virtual attributes $A_1, \ldots, A_n$ and real attributes $B_1, \ldots, B_m$. Each virtual $A_i$ carries a declared domain $\mathrm{dom}(A_i)$, the values its \texttt{DOMAIN} clause lists (any value if it has none), and an enrichment function $f_{A_i}$ that computes $A_i$ from a tuple's other attributes. We call $f_{A_i}$ \emph{honest} if every value it returns lies in $\mathrm{dom}(A_i)$, and we assume honest functions from here on. A function need not be honest in practice; Section~\ref{sec:impl-probe} describes how \system{} detects a value outside the domain and what the analyst does then.

A cell $t[A_i]$ is either \emph{missing} (not yet computed) or holds a value. The middleware keeps a \emph{materialization flag} per cell so that a genuine $\NULL$ (``inapplicable'') from a \emph{nullable} attribute is not mistaken for a missing cell. Where the flag does not matter we write $t[A_i] = \NULL$ for a missing cell. Some cells may already be filled by a background job or an earlier \system{} run, so virtual attributes are in general \emph{partially materialized}.

The enrichment function need not be deterministic. The first time a cell is computed, \system{} stores the output and reuses it, so a computed cell has one value. Let $D$ be a partially materialized database. A \emph{completion} $D^*$ of $D$ fills each missing cell with some value in its declared domain. The \emph{fully enriched answer} $Q[D^*_f]$ is the answer $Q$ gives once every cell still missing after \system's run on $D$ is filled by its enrichment function: stored cells are reused, and only the cells that were never computed are filled. 
For \texttt{ORDER BY} $A_i$ \texttt{DESC LIMIT} $k$, ties at rank $k$ are broken by primary key, so that $Q$ has a single answer.

The \emph{conjunctive monotone fragment} of SQL is selection, projection, inner joins, \texttt{GROUP BY} with \texttt{HAVING} over \texttt{MAX}, \texttt{MIN}, or \texttt{SUM}, \texttt{ORDER BY} with \texttt{LIMIT}, and \texttt{DISTINCT}.

\smallskip\noindent\fbox{\parbox{\dimexpr\columnwidth-2\fboxsep-2\fboxrule\relax}{\small
\textbf{Losslessness.} Let $Q$ be a query in the conjunctive monotone fragment whose enrichment functions are honest. From any partially materialized database $D$, \system{} returns the fully enriched answer $Q[D^*_f]$ (Theorem~\ref{thm:lossless}). Stored cells are reused, and the cells left missing cannot change the answer for any value in their domain, so this holds even when an enrichment function is non-deterministic.}}
\smallskip

The guarantee is about $Q$ as declared. When a pairwise condition has been split into per-row columns (Section~\ref{sec:binary}), it is the split form that is answered exactly; Section~\ref{sec:decomp} describes the check offered at declaration.

Losslessness is not the same as accuracy, which depends on the model used for enrichment, whether a full model, a cheaper one, or a proxy cascade~\cite{kang2020supg,patel2024lotus}. \system{} is concerned with answering queries and reusing results, not with model routing~\cite{chen2024frugalgpt,ong2025routellm}.

\system{} returns the fully enriched answer without computing every cell. It skips cells that cannot change the answer: a cell on a row that a filter on stored data or a join already rejects, a cell in a group whose \texttt{HAVING} outcome is already decided, a cell whose row cannot reach the top $k$ of a ranking, or any cell of a \texttt{DISTINCT} column once all its declared values have appeared. On the conjunctive monotone fragment, every cell \system{} enriches could still have changed the answer when it was chosen, apart from a few that cost a call but never make the answer wrong. On other queries, \system{} skips only the cells on rows that filters over stored data reject, which cannot change the answer. The next subsection defines the two ideas behind these savings, settled outcomes and necessary cells.

\subsection{The necessity-filter principle}
\label{sec:correctness}

The rest of the paper builds on the following definitions.

\begin{definition}[Settled]
\label{def:settled}
By an \emph{outcome} of $Q$ we mean any fact its result determines: whether a given tuple is in the answer, whether a group passes its \texttt{HAVING} predicate, or the answer as a whole. An outcome is \emph{settled} by the materialized cells of $D$ when it is the same for every completion $D^*$ of $D$: whatever values the missing cells later receive, the outcome does not change. A yes/no outcome, such as whether a tuple is in the answer, is \emph{settled in} when it holds for every completion of $D$ and \emph{settled out} when it fails for every completion. In Figure~\ref{fig:teaser}, P2's membership in the answer is settled out from the start, since P2 fails the price filter.
\end{definition}

Settled is the classical notion of a certain answer over an incomplete database~\cite{imielinski1984incomplete,libkin2016sql}: an outcome is settled exactly when it is certain across the completions of $D$. What is new is not the definition but its use: Section~\ref{sec:necessity-filter} compiles the certainty test, per attribute, into plain SQL that a standard engine runs.

\begin{definition}[Necessary cell]
\label{def:necessary}
A missing cell $t[A_i]$ is \emph{necessary} for $Q$ on $D$ when it can still change the answer: two completions of $D$ that differ only in the value they give $t[A_i]$ can make $Q$ return different answers. Equivalently, some outcome that depends on $t[A_i]$ is not yet settled. The \emph{necessity filter} for $Q$ on $D$ is the set of all necessary cells.
\end{definition}

Enriching exactly the necessity filter is \emph{correct}, because the cells left missing cannot change the answer, and \emph{minimal} for the state $D$, because every cell it contains is necessary in $D$. In the running example (Figure~\ref{fig:teaser}), the cheap P2 fails \texttt{PRICE > 100} under every completion, so its \texttt{DEFECTIVE} cell is not necessary. P1's cell is necessary, because whether P1 is in the answer depends on its value.

This is the \emph{necessity-filter principle}. The principle is useful only if the filter can be computed without first running the model everywhere, and \system's main result is that it can. On the conjunctive monotone fragment of SQL the necessity filter is itself expressible as ordinary SQL: a per-attribute \emph{probe query} $\nf_Q(A_i)$ whose answer is that attribute's necessary cells. A probe may also return a cell it cannot prove necessary; we call such a cell \emph{slack}, and enriching it costs a model call without ever making the answer wrong.

\subsection{Persistent materialization}
\label{sec:persistence}

\looseness=-1 While the probes minimize which cells a query enriches, the virtual-attribute model adds a second, independent benefit: every enriched cell \emph{persists}. A computed value is stored into the ordinary column that declares it, so it outlives the query that paid for it, and a later query that reads the same cell reuses the stored value instead of calling the model again. This is partial materialization in the classical database sense, applied to model outputs. A pipeline system like Palimpzest reuses cached intermediates only when a later program repeats the identical computation on the same dataset, so a query that needs the same value in a different pipeline re-derives it.

\paragraph{Versions and invalidation}
A stored value goes stale in two cases: when the base row it was computed from is updated, and when the attribute's function, prompt, or model is revised. In both cases the middleware resets the affected cells to missing. An application that updates base rows passes their keys to the middleware, which resets the cells of every virtual attribute that reads those rows; and each attribute is registered with a version tag (function identity, prompt hash, model name) that the middleware compares with the stored one before each query, resetting the whole column if they differ. Each virtual attribute costs one flag column, a \texttt{SMALLINT} per row that compresses to a constant while all rows share a value: on AirDialogue's 361{,}822 rows, a declared but unmaterialized attribute adds 16\,KB to a 9.2\,MB table (0.18\%), and the materialized five-value \texttt{STATUS} attribute adds 147\,KB.

Reuse has one risk: a wrong value, once stored, can taint later queries as well as the one that computed it. Every semantic-operator system that returns model outputs shares this exposure. Persistence is a property of the schema rather than the engine, so it can be disabled outright, or gated per attribute with user hooks, at the cost of recomputation.

Neither disabling persistence nor resetting cells weakens the guarantee. Losslessness is stated against the state a query finds, and both leave an ordinary partially materialized state. The next query fills the cells it needs from there, with the new function if the function was revised. Persisting the values is a separate benefit: it lets the next query begin where this one stopped.

\subsection{Architecture}
\label{sec:arch-overview}
\label{sec:impl-arch}

\begin{figure*}[t]
\centering
\includegraphics[width=0.9\textwidth]{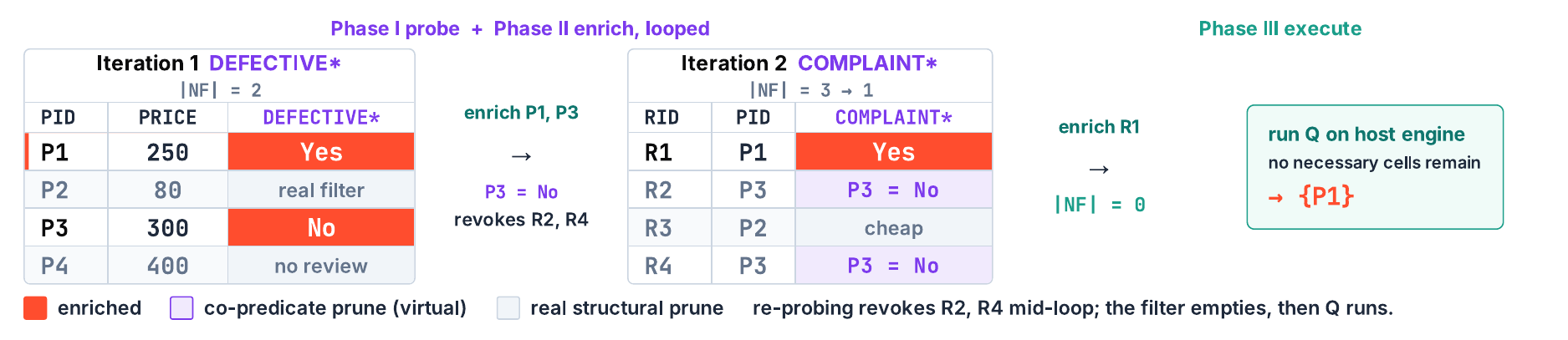}
\caption{The loop of Section~\ref{sec:arch-overview} on the query of Figure~\ref{fig:teaser} ($B = 2$, first batch on \texttt{DEFECTIVE}). The third iteration, whose probes are empty, appears only as Phase~III.}
\Description{The probe and enrich loop on the running example. Iteration 1 probes DEFECTIVE, finds two necessary cells, and enriches P1 as Yes and P3 as No. That removes R2 and R4 from the COMPLAINT probe, so iteration 2 enriches only R1 as Yes. No necessary cells remain, and the host engine runs the query and returns P1.}
\label{fig:farsight-flow}
\end{figure*}

\system{} runs as middleware: a Python orchestrator between the analyst's SQL client and an unmodified relational engine, with no new operators, executor extensions, or recompilation. Declarations register virtual columns with their domains and functions; a separable binary predicate becomes a virtual column per side when it is declared. Each query then runs a three-phase loop (Figure~\ref{fig:farsight-flow}).

\looseness=-1 \emph{Phase I: Identification.} For each virtual attribute $A_i$ referenced by $Q$, \system{} synthesizes a probe query $\nf_Q(A_i)$ and runs it as plain SQL against the current database $D$; its result is the missing cells of $A_i$ that are still necessary (Definition~\ref{def:necessary}). \emph{Phase II: Enrichment.} The outer loop (Section~\ref{sec:iterative}) allocates a batch of $B$ cells, the per-iteration budget, across attributes, draws that many cells from the probe results, runs their enrichment functions, and writes the values back via standard SQL \texttt{UPDATE}. \emph{Phase III: Execution.} When every probe returns empty, \system{} executes the final query (Section~\ref{sec:soundness}) on the host engine over the (more) materialized database and returns the result. Otherwise the loop returns to Phase~I with the updated database. The engine plans the probes and the final query with its own optimizer and indexes, and never calls a model.

Figure~\ref{fig:farsight-flow} traces the loop on the query of Figure~\ref{fig:teaser} with $B = 2$, under an allocation that spends the first batch on \texttt{DEFECTIVE}. In iteration~1 the \texttt{DEFECTIVE} probe returns P1 and P3 (P2 fails the price filter; P4 has no review), the \texttt{COMPLAINT} probe returns R1, R2, and R4, and the loop enriches P1 (\texttt{Yes}) and P3 (\texttt{No}). In iteration~2, P3's \texttt{No} removes R2 and R4 from the \texttt{COMPLAINT} probe, and the loop enriches R1 (\texttt{Yes}). In iteration~3 both probes are empty and Phase~III returns $\{P1\}$: three iterations, two of which enrich, and three model calls where naive enrichment makes eight.

\section{Necessity-Filter Synthesis}
\label{sec:necessity-filter}
From the query $Q$ and the schema we derive, for each virtual attribute $A_i$, a \emph{probe query} $\nf_Q(A_i)$: a plain SQL query, run unmodified on the host engine, whose answer is the necessary cells of $A_i$ (Definition~\ref{def:necessary}). We first follow one query from its instance to its answer, then give the algorithm that builds its probe.

In SQL, a virtual column $A_i$ has a companion flag column \texttt{A\_i\_m}, the per-cell materialization bit of Section~\ref{sec:notation}. The flag is 1 once the cell is computed, and 0 while it is missing. Probes test whether a cell is missing through this flag.

\paragraph{Example: from query to answer} \looseness=-1  Extend the running schema with a counting query: products over \$100 with more than one complaint,
\par\noindent\begin{minipage}{\columnwidth}
\begin{lstlisting}[language=SQL,basicstyle=\footnotesize\ttfamily]
SELECT P.PID FROM PRODUCTS P JOIN REVIEWS R
  ON P.PID = R.PID
WHERE P.PRICE > 100
GROUP BY P.PID
HAVING SUM(R.IS_COMPLAINT) > 1
\end{lstlisting}
\end{minipage}\par
\begin{figure*}[t]
\centering
\includegraphics[width=\textwidth]{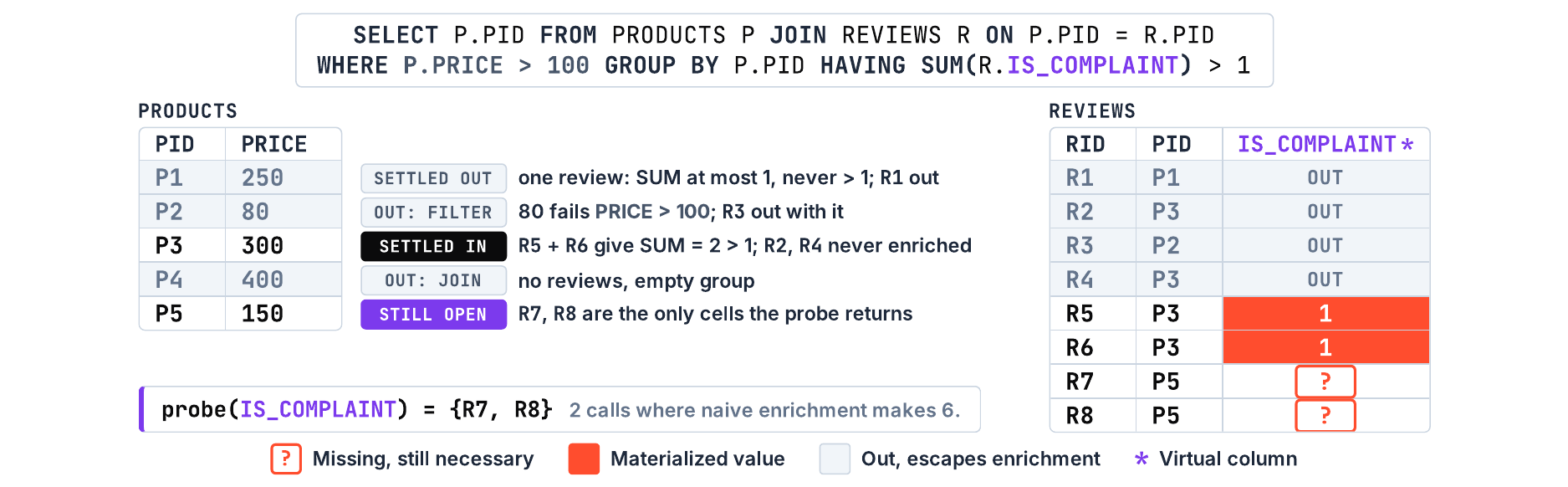}
\caption{The instance of Section~\ref{sec:necessity-filter}: the query's conditions remove the reviews of P2 and P1, P4 has none, and P3's group is already settled; the probe returns only P5's reviews, R7 and R8.}
\Description{A counting query with its PRODUCTS and REVIEWS tables. P1 is settled out because one review cannot exceed the threshold, P2 fails the price filter, P3 is settled in by two stored complaints, and P4 has no reviews. P5 is still open, so the probe returns its two missing cells, R7 and R8.}
\label{fig:nf-levers}
\end{figure*}

\noindent
\looseness=-1 where \texttt{IS\_COMPLAINT} with domain $\{0,1\}$ is virtual, the counting form of the running example's complaint test (Figure~\ref{fig:teaser}), and everything else is stored. Figure~\ref{fig:nf-levers} shows the instance: five products, eight reviews, six \texttt{IS\_COMPLAINT} cells missing and two already materialized to 1 (R5 and R6, both on P3). P2 costs 80 and fails the price filter; no enrichment changes that, so its review R3 never needs the model. P4 has no reviews, so it has no cell to compute. P1 has a single review. Even if that review is a complaint, P1's count is only 1, so its \texttt{HAVING} clause can never pass and R1 is unnecessary. P3 already holds two materialized complaints; its \texttt{HAVING} clause already passes, so R2 and R4 can no longer change anything. Only P5 survives every test with its two reviews undetermined, so the probe must return exactly $\{R7, R8\}$. As SQL, this reasoning is the probe this section derives. Its comments $\mathit{JC}$, $\mathit{GC}$, and $\mathit{SC}$ name the three conditions built in Sections~\ref{sec:nf-closure} and~\ref{sec:nf-leaf}:
\begin{lstlisting}[language=SQL,basicstyle=\footnotesize\ttfamily]
SELECT R.RID FROM REVIEWS R
WHERE R.IS_COMPLAINT_m = 0      -- missing
  AND EXISTS (SELECT 1 FROM PRODUCTS P
       WHERE P.PID = R.PID
         AND P.PRICE > 100)     -- JC
  AND <group can still pass:
       materialized + missing > 1>   -- GC
  AND <group not already in:
       materialized sum <= 1>        -- SC
\end{lstlisting}
\looseness=-1 With a batch of one cell, the loop enriches R7, and the model finds no complaint. The second probe drops R8 as well: P5's best possible sum is now $0 + 1 = 1$, so its group can no longer pass. Every probe is now empty, so the middleware runs the final query, which reads only materialized cells and returns $\{P3\}$. One model call settles the query, where naive enrichment makes six.

\subsection{The probe algorithm}
\label{sec:nf-generic}

Fix the virtual attribute $A_i$, and let $R_i$ be the relation that declares it: the \emph{probe relation}, \texttt{REVIEWS} in the example. The probe relies on two families of pruning. \textsc{PredicatePruning} (Algorithm~\ref{alg:rowsurvival}) returns a condition $\mathit{PC}$ that rejects cells on tuples the query's predicates reject. \textsc{SettlementPruning} returns a condition $\mathit{SC}$ that rejects cells whose outcome is settled (Definition~\ref{def:settled}). In the example, $\mathit{PC}$ removes R3 and R1, and $\mathit{SC}$ removes R2 and R4:
\begin{lstlisting}[language=SQL,basicstyle=\footnotesize\ttfamily,escapeinside={(*@}{@*)}]
SELECT R_i.pk FROM R_i
WHERE R_i.A_i_m = 0  -- the cell is missing
  AND <PC>           -- Algorithm 1
  AND <SC>           -- (*@not yet settled@*)
\end{lstlisting}
The two families are complementary: predicate pruning keeps every tuple that \emph{might} still survive, while settlement trusts only values on tuples that \emph{certainly} do, those whose predicates and join partners are all materialized and passing. We first assume that $A_i$ occurs once in $Q$ and drop this assumption at the end of the section.

\subsection{Predicate-based pruning}
\label{sec:nf-closure}

Predicates on attributes other than $A_i$ can eliminate the need to probe a cell: if a tuple cannot satisfy them, its cells cannot matter. Three kinds of predicate contribute: (a) selection predicates, (b) join predicates, and (c) the \texttt{GROUP BY}~/~\texttt{HAVING} clause. We take them in order; each step adds a conjunct to the probe.

\paragraph{(a) Selection predicates.} \looseness=-1  We create one condition for each selection predicate $p$ of $Q$ on the probe relation $R_i$ that does not read $A_i$. If $p$ reads only real columns, the condition is $p$ itself. If $p$ reads another virtual attribute $A_j$, the condition is $(\texttt{A\_j\_m} = 0 \,\vee\, p)$, which we call a \emph{co-predicate guard}. The guard keeps a tuple while its $A_j$ cell is missing or passes $p$, and rejects the tuple once the cell is computed and fails. The rejection is permanent, because a written value never changes (Section~\ref{sec:notation}). A predicate that reads $A_i$ itself contributes nothing: that cell is missing on every probed tuple, so the predicate can neither pass nor fail.

The guard is what prunes conjunctions of virtual attributes. In the query of Figure~\ref{fig:teaser}, \texttt{COMPLAINT}'s probe carries $(\texttt{DEFECTIVE\_m} = 0 \,\vee\, \texttt{DEFECTIVE} = \text{`Yes'})$ on the joined product. Once a product's image comes back not defective, its reviews leave the probe.

We write $\mathit{LC}$ for the conjunction of these \emph{local conditions} of $R_i$ (lines 1--4 of Algorithm~\ref{alg:rowsurvival}). The probe's \texttt{WHERE} clause is now \texttt{A\_i\_m = 0 AND <LC>}. In the counting example, \texttt{REVIEWS} has no selection predicate, so $\mathit{LC}$ is empty. The price filter is on \texttt{PRODUCTS} and reaches the probe through the join, in step (b).

\paragraph{(b) Join predicates.} Pruning also flows through joins. To exploit this systematically we push the condition on $A_i$ as far up the query tree as commutativity allows, which gives every join condition the chance to prune tuples before any enrichment.

\looseness=-1 We first build a join graph. Each relation of $Q$ is a node; each join is an edge between the two relations it joins, labeled with its join condition; and each node is tagged with the attributes, real or virtual, that its local conditions read. In the example the graph is one edge between \texttt{REVIEWS} and \texttt{PRODUCTS}, labeled \texttt{P.PID = R.PID}, with \texttt{PRODUCTS} tagged \texttt{PRICE}.

\looseness=-1 We then compute the \emph{closure} $C(A_i)$: the set of relations whose join conditions and local conditions can reduce the probes of $A_i$. Start with $C = \{R_i\}$. For each relation $R_j$ in $C$ and each edge from $R_j$ to a neighbor $R_k$ not yet in $C$, look at the edge's join condition:
\begin{itemize}
\item \emph{Real--real.} Both join attributes are real, so $R_k$ can prune an $R_j$ tuple; add $R_k$ to $C$ with the condition as written.
\item \emph{Virtual--real.} The $R_j$-side attribute is virtual and the $R_k$ side real. The join can still eliminate an $R_j$ tuple whose key cell is already materialized and matches no $R_k$ tuple. We therefore add $R_k$ to $C$ with the condition in the form of step (a), $(\texttt{key\_m} = 0 \,\vee\, \text{condition})$. When the $R_j$-side attribute is $A_i$ itself, its cell is missing on every probed tuple, so this form is always true and prunes nothing. One weaker test remains if $R_k$ has a real selection $P$: \texttt{EXISTS (SELECT 1 FROM} $R_k$ \texttt{WHERE} $P$\texttt{)}. If no $R_k$ tuple satisfies $P$, no completion of $A_i$ can join through this edge, so the test is sound. We call it filter lifting.\label{sec:nf-lifting}
\item \emph{Real--virtual and virtual--virtual.} The $R_k$-side attribute is virtual. A missing value on the $R_k$ side could join with anything, so $R_k$ cannot be used for elimination; we mark it \emph{blocked} and do not add it.
\end{itemize}
Repeat until $C$ stops growing (lines 5--9 of Algorithm~\ref{alg:rowsurvival}). Cycles in the join graph are not a problem: membership in $C$ only grows, so the fixpoint exists and every crossed edge's test remains sound. The closure yields the \emph{join conditions} $\mathit{JC}$: one \texttt{EXISTS} subquery that chains the closure's join conditions, each member relation carrying its own local conditions in the forms of step (a). The probe's \texttt{WHERE} clause becomes \texttt{A\_i\_m = 0 AND <LC> AND <JC>}. In the example, the single edge is real--real on \texttt{PID}, so $C(\texttt{IS\_COMPLAINT}) = \{\texttt{REVIEWS}, \texttt{PRODUCTS}\}$ and $\mathit{JC}$ is the \texttt{EXISTS} subquery of the example's probe, which eliminates R3: its only join partner is P2, and P2 fails the price filter inside the \texttt{EXISTS}. This chain of per-edge existence tests is classical semi-join reduction~\cite{yannakakis1981algorithms}.
\paragraph{(c) The \texttt{HAVING} bound.} The \texttt{GROUP BY}~/~\texttt{HAVING} clause rejects whole groups, and a rejected group's cells are unnecessary. A group is rejected the moment it can no longer reach its threshold: fill every missing cell in the group with the extreme of its declared domain, and if the aggregate still fails the \texttt{HAVING} predicate, no completion can save it. In the example this is what removed R1: P1 has one review, and even filled to a complaint its sum is $1 \not> 1$, so the group is \emph{settled out}. The resulting condition $\mathit{GC}$ keeps a cell only while its group could still pass (line 11 of Algorithm~\ref{alg:rowsurvival}); in the example it is the best-case sum of the group's reviews, materialized values kept and missing cells filled to 1,
\par\smallskip\noindent\begin{minipage}{\columnwidth}
\begin{lstlisting}[language=SQL,basicstyle=\footnotesize\ttfamily]
(SELECT SUM(CASE WHEN R2.IS_COMPLAINT_m = 1
            THEN R2.IS_COMPLAINT ELSE 1 END)
   FROM REVIEWS R2
  WHERE R2.PID = R.PID) > 1
\end{lstlisting}
\end{minipage}\par\smallskip\noindent
For P3's and P5's reviews the best case is at least 2, so they stay. Table~\ref{tab:settlement} lists this test in its \texttt{SUM} row, under settled out. $\mathit{GC}$ is the negation of the settled-out side. It is valid only when the group keys are real, the \texttt{SELECT} list holds only the keys, and the domain is bounded (for \texttt{SUM}, also non-negative, with no join that multiplies the aggregated rows); otherwise $\mathit{GC}$ is \textbf{true}. After this step the probe's \texttt{WHERE} clause is \texttt{A\_i\_m = 0 AND <LC> AND <JC> AND <GC>}.

\begin{algorithm}[t]
\caption{\textsc{PredicatePruning}$(Q, A_i)$: conditions that reject tuples}
\label{alg:rowsurvival}
\begin{algorithmic}[1]
\State $\mathit{LC} \gets \textbf{true}$
\For{each selection predicate $p$ of $Q$ on $R_i$ not reading $A_i$}
    \If{$p$ reads only real columns} $\mathit{LC} \gets \mathit{LC} \wedge p$
    \Else{} $\mathit{LC} \gets \mathit{LC} \wedge (\texttt{A\_j\_m} = 0 \vee p)$ \Comment{$p$ reads $A_j$}
    \EndIf
\EndFor
\State $C \gets \{R_i\}$
\Repeat
    \For{each edge from $R_j \in C$ to $R_k \notin C$}
        \State add $R_k$ to $C$ unless $R_k$'s join attribute is virtual \Comment{blocked}
    \EndFor
\Until{$C$ stops growing}
\State $\mathit{JC} \gets \texttt{EXISTS}$ chain over $C$: join conditions (in the form of line~4 when the near side is virtual), each member's local conditions
\State $\mathit{GC} \gets$ the group can still reach its \texttt{HAVING} threshold (Table~\ref{tab:settlement}, settled-out column; \textbf{true} if no valid test)
\State \Return $\mathit{LC} \wedge \mathit{JC} \wedge \mathit{GC}$
\end{algorithmic}
\end{algorithm}

\begin{table}[t]
\centering
\footnotesize
\caption{Settlement tests. Materialized values are read only on tuples that certainly survive the query (Section~\ref{sec:nf-generic}); missing cells are filled to domain extremes; \texttt{MIN} mirrors \texttt{MAX}. If a validity condition fails, the test does not fire.}
\label{tab:settlement}
\scriptsize
\setlength{\tabcolsep}{3.5pt}\renewcommand{\arraystretch}{0.95}
\begin{tabular}{@{}p{0.185\linewidth}p{0.24\linewidth}p{0.24\linewidth}p{0.21\linewidth}@{}}
\toprule
Outcome & Settled in & Settled out & Valid when \\
\midrule
\texttt{DISTINCT} $A_i$ & --- (a missing cell's value is unknown) & all of $\mathrm{dom}(A_i)$ already output & non-nullable, bounded domain \\
\addlinespace[2pt]
\texttt{MAX($A_i$)>c} per group & a materialized value ${>}\,c$ & fill to $\max(\mathrm{dom})$ still ${\leq}\,c$ & bounded domain; real group keys; keys-only \texttt{SELECT} \\
\addlinespace[2pt]
\texttt{SUM($A_i$)>c} per group & materialized sum ${>}\,c$ & fill to $d_{\max}$ still ${\leq}\,c$ & as \texttt{MAX}, plus non-negative domain, no row-multiplying join \\
\addlinespace[2pt]
\texttt{ORDER BY} $A_i$ \texttt{DESC LIMIT} $k$ & (kept: the ranked rows are the output) & $b(t) < \tau_k$, the $k$-th materialized value & declared per-row bound $b(t)$; key tie-break \\
\bottomrule
\end{tabular}
\end{table}

\subsection{Settlement-based pruning}
\label{sec:nf-leaf}

\looseness=-1 One can also prune when the result is already \emph{settled}: no tuple is rejected, but the materialized values fix the outcome, so the missing cells cannot change it. We call such values \emph{deciding values}. In the example, P3 holds two materialized complaints against a threshold of 1, so its verdict is fixed whatever R2 and R4 hold.

\textsc{SettlementPruning} builds one condition $\mathit{SC}$ that keeps a cell only while its outcome is still open. Each occurrence of $A_i$ feeds one outcome: a \texttt{HAVING} group, a rank, or a \texttt{DISTINCT} set. Table~\ref{tab:settlement} lists the four tests \system{} supports. For \texttt{HAVING}, $\mathit{SC}$ uses the settled-in side, since $\mathit{GC}$ already covers the settled-out side; for \texttt{TOP-K} and \texttt{DISTINCT} it uses the settled-out test. When a validity condition fails, or when $A_i$ is only tested or used as a join key, $\mathit{SC}$ is \textbf{true} and keeps every cell, which is always sound.

Filling missing cells with domain extremes is also what makes the tests executable as SQL. In SQL, a direct comparison with a missing cell evaluates to \textsf{unknown}. Membership in the current answer is not a usable test either.

\paragraph{HAVING} \looseness=-1  For \texttt{GROUP BY $K$ HAVING $\mathit{agg}(A_i)\,\theta\,c$} with $A_i$ read only by the aggregate, a group is settled in when its materialized members alone decide the predicate: one \texttt{MAX} value above $c$, or a materialized \texttt{SUM} already past $c$. The validity conditions of Table~\ref{tab:settlement} make both sides safe.

Every group key in $K$ must be real. The tests bound each group from its known members, and a row whose key cell is missing has no known group yet. When a key is virtual, \system{} therefore does not apply the settlement tests and enriches those cells as usual.

The \texttt{SELECT} list must hold the group keys and nothing else. Any other output column is computed from the group's rows, so a settled group's missing cells would still be needed: an aggregate over $A_i$ needs every value, and even \texttt{COUNT(*)} depends on which rows survive their own predicates.

\texttt{SUM} has two further conditions. Its domain must be non-negative, so that the materialized sum only grows and the fill bound only shrinks. No join may multiply the aggregate relation's rows. A foreign-key join is safe, since it preserves each row's single contribution. \texttt{MAX} and \texttt{MIN} transfer across any join, since duplication never changes them.

\paragraph{TOP-K} For \texttt{ORDER BY $A_i$ DESC LIMIT $k$}, let $\tau_k$ be the $k$-th largest value of $A_i$ materialized on tuples that certainly survive. A missing cell on row $t$ stays in the probe only if $b(t) \geq \tau_k$, where $b(t)$ is a declared per-row upper bound on $A_i$, a SQL expression over $t$'s real columns (for example, a negativity score bounded by the review's length). For \texttt{TOP-K}, honesty (Section~\ref{sec:notation}) also requires that the function never return a value above $b(t)$. Without a declared bound, $b(t) = \max(\mathrm{dom}(A_i))$, which $\tau_k$ never exceeds, so the test cannot prune. The comparison is non-strict because a bound equal to $\tau_k$ can still tie. Ties resolve by a deterministic primary-key tie-break, pinned in the executed query as \texttt{ORDER BY $A_i$ DESC NULLS LAST, pk}, so every strategy and engine returns the same $k$ rows.

\paragraph{DISTINCT} \looseness=-1  For \texttt{SELECT DISTINCT $A_i$}, the declared domain bounds what any missing cell can add: on \texttt{SELECT DISTINCT COLOR FROM PRODUCTS} with eight declared colors, once all eight appear among materialized cells on surviving rows, every missing \texttt{COLOR} cell is redundant and the column is \emph{saturated}. The condition is
\begin{lstlisting}[language=SQL,basicstyle=\footnotesize\ttfamily]
... AND (SELECT COUNT(DISTINCT A_i) FROM R
         WHERE A_i_m = 1 AND <survives>)
        < |dom(A_i)|
\end{lstlisting}
For a nullable attribute the rule is disabled outright: a missing cell could resolve to a genuine $\NULL$, which DISTINCT outputs as its own value, so saturation is never claimed.

\paragraph{Compilation.}\label{sec:nf-fullform} Each test compiles to a correlated subquery written verbatim into the probe and wrapped in \texttt{IS TRUE}. SQL's three-valued logic can leave a comparison \textsf{unknown}, for example when a group with no materialized member sums to $\NULL$. The wrapper counts \textsf{unknown} as \emph{not settled}. Without it, the probe would drop cells that are still necessary. The probe at the start of this section is the template of Section~\ref{sec:nf-generic} with its slots named.

\paragraph{When no test applies.} Every settlement test leans on the declared domain. Small known domains (sentiment in $\{\text{pos}, \text{neg}\}$, urgency in $[1, 10]$) give tight bounds. Unbounded or undeclared domains (free-form summaries) give none: no settlement test fires and predicate-based pruning is the only reduction, sound and never worse than naive enrichment. \system{} saves most on workloads that place small-domain attributes in \texttt{WHERE}, \texttt{HAVING}, and \texttt{ORDER BY} and keep free-form text in \texttt{SELECT}, where every surviving cell is necessary.

\paragraph{Generalizations.} When $A_i$ occurs several times in $Q$, we run the reasoning once per occurrence and keep a missing cell until \emph{every} occurrence releases it. What an occurrence contributes depends on where it appears. In a selection predicate, it adds nothing to $A_i$'s own probe and only guards the probes of other attributes. As a join key, it takes the form of step (a). In an aggregate, a ranking, or a \texttt{DISTINCT}, it contributes its settlement condition, and $\mathit{SC}$ is the disjunction of these per-occurrence conditions.

An occurrence in a plain \texttt{SELECT} list, which we call \emph{projected}, has no settlement test. The cell's value is itself part of the output, so $\mathit{SC} \equiv \textbf{true}$ and every surviving missing cell is enriched. There are two exceptions. Under \texttt{DISTINCT}, saturation applies. When the projected attribute is also the ranking key, the \texttt{TOP-K} threshold applies, because a row provably outside the top $k$ never reaches the output. A self-joined table is handled per alias.

\subsection{Soundness}
\label{sec:soundness}
\system{} does not execute $Q$ verbatim over the pruned state, where cells the probes proved unnecessary are still missing and stored as $\NULL$. In most positions plain SQL handles them the way our tests assume: an aggregate skips a $\NULL$ and a comparison over one fails. Two positions do not. \texttt{DISTINCT} outputs a stored $\NULL$ as a value of its own, so a saturated column would grow a spurious row; and on engines whose descending sort places $\NULL$s first, \texttt{ORDER BY} would rank pruned rows on top. The \emph{final query} $\widehat{Q}$ closes both: it is the user's SQL with every read of a virtual attribute guarded to materialized cells (\texttt{A\_i\_m = 1}) and, under \texttt{ORDER BY \ldots{} LIMIT}, the tie-break pinned as \texttt{ORDER BY $A_i$ DESC NULLS LAST, pk} (Section~\ref{sec:nf-leaf}). A projected attribute is always enriched on surviving rows (Section~\ref{sec:nf-leaf}), so the guard drops no output row.
On a state with no missing cells the guards are vacuous and $\widehat{Q}$ coincides with $Q$ up to the deterministic tie order.

We now state the guarantee formally, over the conjunctive monotone fragment of Section~\ref{sec:notation}. Part~(b) of the theorem sets aside \emph{slack} cells, the ones a probe returns without being able to prove them necessary. A returned cell is slack in one of four situations. The cell may reach the answer along more than one path, as when $A_i$ occurs twice in $Q$. A settlement test may be switched off, as when a validity condition in Table~\ref{tab:settlement} fails. The tuples that reach the outcome may be unknown, as when the joins form a cycle. The declared domain may already decide the outcome, as when every value of $\mathrm{dom}(A_i)$ passes the predicate. Each situation is decided by $Q$, the declarations, and the materialized cells, without calling a model.

\begin{theorem}[Losslessness and minimality]
\label{thm:lossless}\label{thm:minimal}
Let $Q$ be in the conjunctive monotone fragment, let every enrichment function be honest, and let $D$ be any partially materialized state. Let $S = \bigcup_i \nf_Q(A_i)[D]$ be the cells the probes return and $D'$ the state after enriching exactly $S$. Then
\begin{itemize}
    \item[\textbf{(a)}] $\widehat{Q}[D'] = Q[D^*_f]$ under the deterministic tie order.
    \item[\textbf{(b)}] Every cell in $S$ that is not slack is necessary for $Q$ on $D$ (Definition~\ref{def:necessary}).
\end{itemize}
\end{theorem}

Part~(a) says we enrich enough; part~(b) says we do not enrich too much. Appendix~\appref{app:proof}{D} proves both. Across iterations, minimality holds per state, not globally. A cell can still turn redundant in hindsight, when a value enriched later in the same batch or a later iteration would have settled its outcome first.
The proof of Theorem~\ref{thm:lossless} relies on two facts: $D^*_f$ agrees with $D'$ on every stored cell and is a completion of $D'$ within the declared domains (Section~\ref{sec:notation}), and the enrichment functions are honest. The proof of (a) is by structural induction on the operator tree: each pruning rule discharges \emph{invariance}, that the materialized values decide the outcome the same way under every completion, and \emph{reproduction}, that $\widehat{Q}$ over the pruned state reaches the same decided outcome. \texttt{MIN} is anti-monotone but belongs to the fragment because it uses the same fill-to-extreme test. The proof of (b) takes a returned cell that is not slack and builds two completions that differ only in that cell and give different answers.

\begin{proposition}[Termination]
\label{prop:termination}
The loop of Section~\ref{sec:arch-overview} ends after at most $\sum_i |\nf_0[A_i]| + 1$ iterations, where $\nf_0[A_i]$ is the first probe result for $A_i$, and it returns $Q[D^*_f]$.
\end{proposition}

\noindent While some probe is non-empty, every iteration enriches at least one cell. A written cell stays materialized, so the missing cells the probes can return strictly decrease. When every probe is empty, part~(a) of Theorem~\ref{thm:lossless} applies with $S = \emptyset$, and $D^*_f$ of the final state equals that of the initial one, since written cells are reused. Appendix~\appref{app:proof-term}{D.3} gives the full proof.

\section{Binary Semantic Predicates}
\label{sec:binary}

\looseness=-1 A \emph{binary} semantic predicate relates two rows rather than classifying one: whether two reviews take opposite sentiment, whether a CPU fits a motherboard, whether two product images show the same object. Evaluated directly it calls the model on every pair, quadratic in the input. Call a binary predicate $p$ \emph{separable} when it factors as $p(a,b) = f(g(a), h(b))$: each side reduces to a per-row feature, and the relationship is an ordinary comparison of the two features. We call $f(g(a), h(b))$ the \emph{factored form} of $p$. A separable predicate decomposes into unary virtual attributes joined relationally; a \emph{matching} predicate, whose truth depends on the two rows jointly, does not factor and stays a per-pair evaluation.

\subsection{Separable predicates: decomposition at declaration}
\label{sec:decomp}

The analyst declares the binary predicate in natural language; a one-shot LLM call at declaration proposes per-side feature extractions and a relational rewrite. For a ``compatible parts'' predicate over \texttt{CPU} and \texttt{Motherboard}, the proposal might be
\[
\begin{aligned}
&c.\texttt{socket} = m.\texttt{socket} \;\wedge\; c.\texttt{power\_req} \le m.\texttt{power\_supply}\\
&\quad\wedge\; c.\texttt{form\_factor} = m.\texttt{form\_factor}.
\end{aligned}
\]

The analyst reviews and commits it once, as part of the declaration and before any query runs: each feature becomes a unary virtual attribute, the predicate a view joining on those features, and every query over it runs as ordinary unary execution (Section~\ref{sec:necessity-filter}).

\looseness=-1 Queries evaluate the factored form the analyst accepted, so losslessness holds for that form. Nothing at query time detects a factored form that misrepresents the predicate, so declaration measures the agreement instead: a \emph{conformance check} runs both forms through the model on a sample of pairs and reports the pairs where they disagree before the analyst accepts the proposal. No query repeats the check; accepting remains the analyst's decision.

\subsection{Matching predicates: per-pair evaluation}
\label{sec:binary-fallback}

A matching predicate does not factor, because its comparison needs both rows at once. \system{} evaluates the predicate per pair. The necessity-filter principle still prunes the pair space. Let $L$ and $R$ be its two relations, and $\sigma$ the selection by the query's real predicates. The necessary pairs are those of $\sigma(L)\times\sigma(R)$ that pass the remaining joins, and evaluating the model on all of them is lossless.

\looseness=-1 This recovers the cheap real-side pushdown but not the quadratic-to-linear reduction: the fallback costs $O(|\sigma(L)|\cdot|\sigma(R)|)$ model calls, matching the cost of an operator pipeline that pushes the same predicates. Reducing the call count below the survivor product requires a cheap, high-recall candidate generator (the blocking step of entity resolution, itself a separable surrogate, or the feature filters of FDJ, a featurized-decomposition join~\cite{zeighami2026fdj}, which prune pairs under a recall target before the model judges each survivor). 
The last row of Table~\ref{tab:results} reports the two matching joins, Q8 and Q9.

\section{Iterative Execution}
\label{sec:iterative}

\subsection{The outer loop}
\label{sec:outer-loop}

\begin{algorithm}[t]
\caption{\system{}: iterative probe and prune}
\label{alg:farsight}
\begin{algorithmic}[1]
\Require Query $Q$, database $D$ with referenced virtual attributes $\mathcal{A} = \{A_1, \ldots, A_n\}$, batch size $B$
\Ensure $Q[D^*_f]$
\Loop
    \State $\nf[A_i] \gets$ result of $\nf_Q(A_i)$ on $D$, sorted by key, for each $A_i \in \mathcal{A}$
    \If{$\nf[A_i] = \emptyset$ for every $A_i$}
        \State \Return $\widehat{Q}$ executed on $D$ by the host engine \Comment{Section~\ref{sec:soundness}}
    \EndIf
    \State $(B_i) \gets \textsc{AllocateBudget}(\{|\nf[A_i]|\}, \{\mathrm{cost}(f_{A_i})\}, B, H)$ \Comment{Algorithm~\ref{alg:allocate}}
    \For{$A_i \in \mathcal{A}$ with $B_i > 0$}
        \State $S \gets$ seeded uniform sample of $\min(B_i, |\nf[A_i]|)$ keys from $\nf[A_i]$
        \State $V \gets \{(t, f_{A_i}(D[t])) : t \in S\}$; stop at the first value $\notin \mathrm{dom}(A_i)$
        \State write $V$: \textbf{UPDATE} \textbf{SET} $A_i$, $\texttt{A\_i\_m} = 1$ \textbf{WHERE} key $\in S$ \textbf{AND} $\texttt{A\_i\_m} = 0$
    \EndFor
\EndLoop
\end{algorithmic}
\end{algorithm}

\looseness=-1 Algorithm~\ref{alg:farsight} is the loop of Section~\ref{sec:arch-overview} in full: the probes (line~2), the final query (line~4), allocation (line~5), sampling (line~7), enrichment with the domain check (line~8), and a write-back that skips any cell already written (line~9).

\subsection{Budget allocation}
\label{sec:allocate}

\textsc{AllocateBudget} (line~5) splits the batch across the attributes with pending cells. Algorithm~\ref{alg:allocate} gives three rules. \emph{Proportional} allocation gives each attribute a share proportional to its probe size per unit cost, where $\mathrm{cost}(f_{A_i})$ is a declared constant, 1 by default:
\begin{equation}
B_i = \left\lfloor B \cdot \frac{w_i}{\sum_j w_j} \right\rfloor,
\qquad
w_i = \frac{|\nf[A_i]|}{\mathrm{cost}(f_{A_i})}.
\label{eq:allocate}
\end{equation}
\emph{Round-robin} ignores sizes and costs. \emph{Rate rank}, the default, gives the whole batch to the attribute whose past enrichments removed the most cells from the other attributes' probes, per cell enriched.

Allocation never affects the answer, and when attributes prune independently it cannot change the total cost either. When attributes are coupled, through a co-predicate guard (Section~\ref{sec:nf-closure}) or by sharing a \texttt{HAVING} group, the schedule also decides how many enriched cells turn out redundant in hindsight. Proportional allocation spends most of the batch on the largest probe, which on a conjunctive join is the wrong choice: the small, selective conjunct is the one whose failures release the large side. On a conjunctive join from iPDB's benchmark, proportional allocation costs 50{,}213 cells and rate rank 3{,}305. Rate rank measures the release directly, so it needs no hint about which conjunct is selective; its only inputs are the probe sizes the loop has already computed and the shares it has already given, with no prior selectivity or cost model. In the first iteration nothing has been observed, so the batch is split evenly. A cost-aware variant ranks by release rate per unit cost.

\begin{algorithm}[t]
\caption{\textsc{AllocateBudget}: three rules}
\label{alg:allocate}
\begin{algorithmic}[1]
\Require probe sizes $n_i = |\nf[A_i]|$, costs $c_i$, budget $B$; for rate rank, the history $H$: the last iteration's sizes $n'_i$ and enriched counts $e_i$
\Ensure shares $B_i \leq n_i$ with $\sum_i B_i \leq B$
\If{proportional} \Comment{Equation~\ref{eq:allocate}}
    \State $B_i \gets \min(\lfloor B w_i / \textstyle\sum_j w_j \rfloor, n_i)$; leftover to the largest fractional remainders
\ElsIf{round-robin}
    \State one cell at a time to attributes with $B_i < n_i$, in cyclic order, until $B$ are given
\Else \Comment{rate rank (default)}
    \For{each $A_i$ with $e_i > 0$}
        \State $r_i \gets \frac{1}{e_i}\sum_{j \neq i} \frac{\max(0,\; n'_j - n_j - e_j)}{|\{k \neq j : e_k > 0\}|}$ \Comment{cells released per cell}
    \EndFor
    \If{some $A_i$ with $n_i > 0$ has a rate}
        \State all $B$ (up to $n_i$) to the one with the highest $r_i$; ties: smaller $n_i$, then name
    \Else{} split $B$ evenly over the $A_i$ with $n_i > 0$
    \EndIf
\EndIf
\end{algorithmic}
\end{algorithm}

An attribute keeps its last rate until it is enriched again. Every rule gives at least one cell to an attribute with pending cells while some probe is non-empty (proportional allocation through its remainder pass), which termination (Proposition~\ref{prop:termination}) needs.

\paragraph{Batch size and sampling.}
The batch size $B$ trades probe overhead against freshness: a larger batch runs fewer probes but enriches some cells that a probe run partway through the batch would have released. Within its share, each attribute's cells are a uniform sample of its probe result, drawn with a fixed seed from the result sorted by key, so a seed reproduces a run on any engine.

\section{Middleware Implementation}
\label{sec:impl}

\subsection{Enrichment functions and the loop}
\label{sec:impl-enrich}

An enrichment function is a Python function that takes one row, passed as a map from column names to values, and returns a value in $\mathrm{dom}(A_i)$.
It may also take a list of rows and return a list of values. A prompt, a model choice, or an API call lives inside the function, not in the declaration. The orchestrator builds the probes and the final query as SQL strings and sends them through the engine's standard client, running the probes in parallel where the engine allows concurrent reads; it then fetches each sampled cell's row by primary key and calls the functions concurrently when the client allows. Synthesis needs only a SQL parser (we use \texttt{sqlglot}), and the same code runs on DuckDB and SQLite through their DB-API clients, with identical results across our test suite.

\subsection{Write-back and integrity}
\label{sec:impl-probe}

Two implementation details are needed for the guarantees to hold in a running system. First, the write-back \texttt{UPDATE} matches on the relation's primary key, never on rowid: DuckDB rowids are not stable across updates, so a rowid-keyed write-back would be unsound across iterations. It also requires the materialization flag to still be 0, so the first committed value wins and a concurrent writer cannot replace it, which is what keeps every cell single-valued (Section~\ref{sec:notation}); this is all that concurrent writers to a virtual column need, and updates to base rows are handled by invalidation (Section~\ref{sec:persistence}). Second, the write checks each value against the declared domain, and a genuine $\NULL$ result against the attribute's nullable declaration.

When a value fails the check, the query stops with an error naming the value, and the batch is not written.
To recover, the analyst adds the value to the domain with \texttt{ALTER TABLE} and runs the query again. The cells already written are kept, since each lies in the old domain and the new domain contains it; widening can turn a saturated \texttt{DISTINCT} column back into an unsaturated one but never the reverse, so the rerun continues from the written cells and costs only a few extra ones. The check has one limit: it sees only cells that are written. If the probes prune a cell whose value lies outside the domain, that value is never computed, so a wrong domain can let a settlement rule fire early and the answer can miss the value, which is why honest functions are an assumption of the guarantee (Section~\ref{sec:notation}). As an option, the middleware \emph{audits} the domain after the loop: it computes $k$ random still-missing cells on rows the query reads, at a cost of $k$ calls, and raises the domain error if one falls outside the domain.

\section{Experiments}
\label{sec:experiments}

\subsection{Setup}
\label{sec:exp-setup}

\emph{Baselines.} We compare \system{} with three systems and three reference strategies. LOTUS~\cite{patel2024lotus} is run on the same locally served model as \system{}, Qwen2.5-3B-Instruct under vLLM at temperature 0, on the Amazon and BioDEX tasks. Palimpzest v1.5.3~\cite{liu2025palimpzest} is run in its default configuration, and iPDB~\cite{kumarasinghe2026ipdb} is built from source. For these two, and for LOTUS on SemBench, a counting stub stands in for the model endpoint only: it answers each request from gold labels and counts it, while the system's own optimizer and executor decide which requests to send. The reference strategies are \emph{Offline}, which enriches every virtual cell before execution, the ground truth; \emph{Naive}, which enriches every referenced cell on scanned rows; and \emph{OperatorPipeline}, which models pushdown-only semantic-operator execution: real predicates are pushed down, but no join closure, deciding-value, \texttt{DISTINCT}, or co-predicate pruning is applied (Sections~\ref{sec:nf-closure} and~\ref{sec:nf-leaf}; Appendix~\appref{app:expdetail}{A}). \system{} runs on DuckDB in a single configuration: rate-rank allocation (Section~\ref{sec:allocate}), batch size 64 (256 on medical), and each harness's fixed seed. The prototype and every harness are available at \projecturl.

\looseness=-1 \emph{Benchmarks.} SemBench~\cite{lao2025sembench} is a benchmark for semantic query processing over multimodal data. We evaluate its four scenarios with gold-labeled base tables: e-commerce (product images and attributes), medical (audio and X-ray findings), movie (review text), and wildlife (animal images and audio). We further use iPDB's SemanticMovies benchmark, LOTUS's BioDEX extraction task, Amazon reviews under the served model, AG News and 20 Newsgroups under trained classifiers, and two dialogue corpora, AirDialogue (361{,}822 dialogues)~\cite{wei2018airdialogue} and the Action-Based Conversations Dataset (ABCD, 10{,}042 dialogues)~\cite{chen2021abcd}, under the UQE label-hiding methodology~\cite{dai2024uqe}. Four SemanticMovies queries do not run in \system{}; they use a free-text aggregate, a generated relation, a column missing from the released data, and a \texttt{LIMIT} without \texttt{ORDER BY}. A synthetic workload isolates individual mechanisms, and TPC-H's data generator scales it for a data-size study.

\label{sec:exp-exact}
\emph{Protocol.} Each cell's model output is computed once and cached (Section~\ref{sec:notation}), and every strategy and stubbed system reads the same cached oracle. Where gold labels exist, they serve as the oracle. All of them therefore return identical answers, except iPDB on five queries. LOTUS on the served-model rows uses its own prompt, and its answers differ (73 against 61 rows on the selection, 50 against 38 on the join), so there we compare its calls only. The shared cache matters for served models. Under a 16-thread client, the model's own labels change on 0.2 to 1\% of cells between fresh runs (batched decoding), so two uncached runs differ, Naive included. Sequential runs match on every cell.

We checked \system's answers on the 90 queries whose result files record the check, and none has a false-positive or false-negative tuple. Of these, 88 are checked against full enrichment and 58 against the benchmark's gold SQL, and each against at least one (Appendix~\appref{app:checks}{A.9}).

Cost is the number of cells enriched: one semantic predicate evaluated on one row, or one candidate pair for a binary predicate. Cells equal requests on every row of Table~\ref{tab:results} except where a rival packs several cells into one request: LOTUS's e-commerce dialect fuses eight conjuncts into one prompt per product (3{,}994 requests for 31{,}952 cells), and iPDB marshals several tuples per request (311 requests for 4{,}945 tuples on the projected-language query).

\subsection{Comparison across systems}
\label{sec:exp-comparison}
\label{sec:exp-results}
\label{sec:exp-real}
\label{sec:exp-biodex}
\label{sec:exp-sembench}
\label{sec:exp-ipdb}
\label{sec:exp-scale}

\begin{figure}[t]
\begin{minipage}[c]{0.46\textwidth}
\centering
\includegraphics[width=\linewidth]{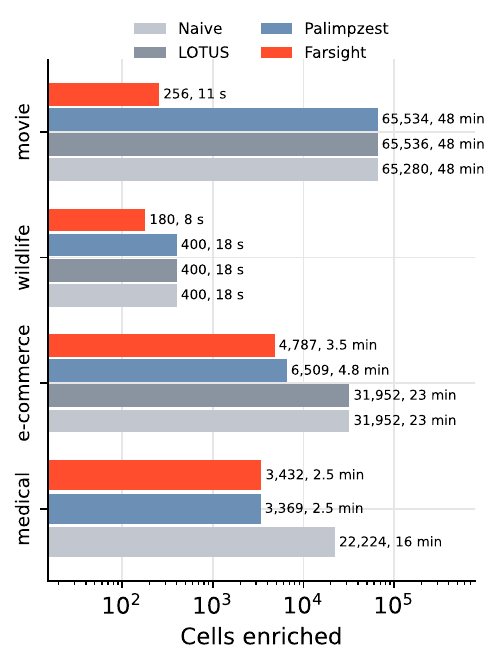}
\end{minipage}\hfill
\begin{minipage}[c]{0.48\textwidth}
\caption{Cells enriched per system on each SemBench head-to-head query; bar labels give cells and their sequential time at 43.9\,ms per cell, the measured text-call latency (Table~\ref{tab:costweights} prices image and audio cells separately); log scale.}
\Description{Bar chart on a log scale of cells enriched on four SemBench queries. Movie: Farsight 256, Palimpzest 65,534, LOTUS 65,536, Naive 65,280. Wildlife: Farsight 180, the other three 400 each. E-commerce: Farsight 4,787, Palimpzest 6,509, LOTUS and Naive 31,952. Medical: Farsight 3,432, Palimpzest 3,369, Naive 22,224.}
\label{fig:exp-sembench}
\end{minipage}
\end{figure}

\begin{table*}[t]
\centering
\caption{Cells enriched by deciding mechanism; every \system{} answer equals Offline's. Rivals: L LOTUS, i iPDB, Z Palimpzest, measured; L$^{*}$ scaled from a verified 600-row LOTUS run; P OperatorPipeline, modeled. Cert.: the fewest cells whose final values prove the answer (Section~\ref{sec:exp-reuse-sub}); an entry $a$ / $b$ gives the two datasets or queries named in the row. Cells equal requests except where a rival packs several cells into one request (Section~\ref{sec:exp-exact}). Movie pair rows count pairs.}
\label{tab:results}
\scriptsize
\setlength{\tabcolsep}{3pt}\renewcommand{\arraystretch}{0.9}
\begin{tabular}{llrrrr}
\toprule
Workload and query & Type & Naive & Rival & \textbf{\system{}} & Cert. \\
\midrule
\multicolumn{6}{l}{\emph{Deciding-value pruning (settlement, Section~\ref{sec:nf-leaf}): not expressible as a relational predicate; the rivals have no mechanism for it}}\\
Synthetic TOP-K & threshold & 4{,}895 & 4{,}895\,{\tiny P} & 830 & 339 \\
Synthetic DISTINCT & saturation & 2{,}000 & 1{,}049\,{\tiny P} & 64 & 3 \\
AG News / 20 Newsgroups, distinct topics & saturation & 4{,}000 & 4{,}000\,{\tiny Z} & 64 & 4 / 20 \\
Amazon, per-product complaint count & HAVING & 3{,}000 & 3{,}000\,{\tiny L$^{*}$} & 2{,}144 & 1{,}993 \\
SemBench wildlife, zebra $\cap$ impala cities & HAVING & 400 & 400\,{\tiny Z} & 180 & 10 \\
iPDB, publications with a negative top-critic review & HAVING & 91{,}763 & 26{,}839\,{\tiny i} & 623 & 271 \\
iPDB, movies with a negative review & HAVING & 91{,}763 & 83{,}553\,{\tiny i} & 10{,}267 & 4{,}918 \\
AirDialogue, per-airport booking threshold & HAVING & 361{,}822 & 361{,}822\,{\tiny P} & 4{,}928 & 2{,}424 \\
ABCD, member-level account-access threshold & HAVING & 10{,}042 & 10{,}042\,{\tiny Z} & 896 & 104 \\
AirDialogue, distinct outcomes & saturation & 361{,}822 & 361{,}822\,{\tiny P} & 192 & 5 \\
ABCD, distinct flows / subflows & saturation & 10{,}042 & 10{,}042\,{\tiny P} & 64 / 1{,}408 & 10 / 96 \\
\midrule
\multicolumn{6}{l}{\emph{Decomposition: a binary semantic join becomes one extraction per row plus a relational join}}\\
BioDEX, paper $\times$ reaction join & binary join & 62{,}400 & 3{,}000\,{\tiny L} & 150 & -- \\
SemBench movie, sentiment pairs (one film) & binary self-join & 65{,}280 & 65{,}536\,{\tiny L} & 256 & 256 \\
SemBench movie, sentiment pairs (all films) & binary self-join & 3{,}998{,}000 & -- & 2{,}000 & 2{,}000 \\
\midrule
\multicolumn{6}{l}{\emph{Co-predicate pruning: a row failing one materialized conjunct leaves every conjunct's filter}}\\
Amazon, complaint $\wedge$ low predicted rating & conjunction & 6{,}000 & 6{,}000\,{\tiny P} & 3{,}005 & 3{,}001 \\
SemBench medical, never-smoker $\wedge$ two modalities & conjunction & 22{,}224 & 3{,}369\,{\tiny Z} & 3{,}432 & 3{,}339 \\
SemBench e-commerce, eight-conjunct filter & conjunction & 31{,}952 & 6{,}509\,{\tiny Z} & 4{,}787 & 4{,}078 \\
Synthetic defect+complaint join & join $\wedge$ conj. & 6{,}895 & 5{,}426\,{\tiny P} & 991 & 788 \\
ABCD, two-conjunct filter & conjunction & 20{,}084 & 5{,}184\,{\tiny P} & 2{,}653 & 2{,}645 \\
iPDB, Hindi movies with a negative review & join $\wedge$ conj. & 96{,}763 & 3{,}220\,{\tiny i} & 3{,}305 & 3{,}163 \\
\midrule
\multicolumn{6}{l}{\emph{Ties: the necessary set is a relational predicate, and every pushdown system computes it}}\\
Amazon (vLLM), low-rated selection & selection & 1{,}500 & 190\,{\tiny L} & 190 & -- \\
Amazon (vLLM), popular-products join & join & 1{,}500 & 668\,{\tiny L} & 668 & -- \\
AirDialogue, real $\wedge$ virtual conjunction & selection & 361{,}822 & 15{,}245\,{\tiny P} & 15{,}245 & 15{,}245 \\
iPDB SemanticMovies, selective join & join & 91{,}763 & 10\,{\tiny i} & 12 & 12 \\
\midrule
\multicolumn{6}{l}{\emph{Floors: the certificate is every cell, or within 0.3\% of it}}\\
Synthetic HAVING, $p \cdot m \approx 0.004$ & rarely decided & 4{,}895 & 4{,}895\,{\tiny P} & 4{,}888 & 4{,}881 \\
SemBench movie, all positive reviews & projected column & 2{,}000 & 2{,}000\,{\tiny P} & 2{,}000 & 2{,}000 \\
iPDB, projected language per movie & projected column & 5{,}000 & 4{,}945\,{\tiny i} & 5{,}000 & 5{,}000 \\
\midrule
\multicolumn{6}{l}{\emph{Fallback: outside the fragment or a count over a virtual predicate; no pruning beyond real-predicate pushdown}}\\
SemBench wildlife, counts and argmax (Q1--Q4, Q10) & count & 66--200 & 66--200\,{\tiny P} & 66--200 & -- \\
SemBench wildlife, image but no audio (Q6) & \texttt{NOT EXISTS} & 266 & 266\,{\tiny P} & 266 & 266 \\
SemBench medical, any modality normal (Q6) & disjunction & 44{,}448 & 44{,}448\,{\tiny P} & 44{,}448 & -- \\
SemBench e-commerce, matching joins (Q8 / Q9) & per pair & 15{,}952{,}036 & 115{,}826 / 25{,}600\,{\tiny P} & 115{,}826 / 25{,}600 & -- \\
\bottomrule
\end{tabular}
\end{table*}

\looseness=-1 Table~\ref{tab:results} and Figure~\ref{fig:exp-sembench} give the per-query results.

\looseness=-1 \emph{Versus LOTUS.} \system{} ties on the flat Amazon queries, where both apply the same real-predicate pushdown, and is ahead wherever an answer settles early or a join decomposes (Table~\ref{tab:results}). On the movie pairs LOTUS's \texttt{sem\_join} compares all $256^2$ pairs, and on the e-commerce filter its fused prompt evaluates all eight conjuncts on every product (31{,}952 cells; Section~\ref{sec:exp-exact}) against \system's 4{,}787, with a one-bit verdict that leaves nothing to reuse. LOTUS cannot run medical, since it has no audio path.

\looseness=-1 \emph{Versus Palimpzest.} Palimpzest pays the full-table cost on queries that settle early (4{,}000 on AG News; 10{,}042 against 896 on an ABCD threshold; 400 against 180 on wildlife). On the two conjunctions, Palimpzest's cost depends on the order in which the query names its filters. On medical Q5, abnormal lung audio is rare (32 of 3{,}337 never-smokers) and an abnormal X-ray is common. Palimpzest pays 3{,}369 cells in the benchmark's written order, audio first, and 4{,}974 reversed. We also ran its optimizer with sentinel sampling and a free, perfect quality signal, and it still did not reorder the filters. It paid 3{,}469 cells in the written order, including 100 sentinel calls, and 5{,}076 reversed. When sentinel sampling could also pick its critique-and-refine filters, which make three calls per record, it paid 8{,}489 to 10{,}381. The reason is that its default policy ranks plans by quality first, and sentinel sampling varies operators, not filter order. \system{} is not told which conjunct is selective and pays 3{,}432, which is 63 cells (1.9\%) above the better order. On the e-commerce filter it pays 4{,}787 against Palimpzest's 6{,}509.

\looseness=-1 \emph{Versus iPDB, on its own benchmark.} Where the plan alone decides the necessary set, the two agree (12 against 10 on the selective join); where a deciding value is needed, \system{} is $8$--$43\times$ ahead. On the projected-column query, where the column is read only in the \texttt{SELECT} list and every cell is necessary (the Floors band of Table~\ref{tab:results}), the cell sets are identical, and iPDB's lower count comes from input dedup, which composes with necessity pruning. On the conjunctive join, iPDB's cost-ordered plan pays 3{,}220 and \system{} 3{,}305. iPDB's answers differ from the fully enriched answer on five queries (86 rows against 91 on the conjunctive join), because its requests carry only the text and a few identical titles and reviews carry different gold labels, so we compare cells only.

\subsection{Farsight's own cost, and cost beyond cells}
\label{sec:exp-overhead}
\label{sec:exp-nonllm}

\begin{table}[t]
\centering
\caption{\system's own cost on seven large queries, default configuration. Probe, fetch, and write-back in seconds; ratio: their sum over the model time at 43.9\,ms per call.}
\label{tab:overhead}
\scriptsize\setlength{\tabcolsep}{2.6pt}\renewcommand{\arraystretch}{0.9}
\begin{tabular}{@{}lrrrrrr@{}}
\toprule
Query & Cells & Iter. & Probe & Fetch & Write & Ratio \\
\midrule
e-commerce Q11 & 16{,}406 & 269 & 8.4 & 7.8 & 1.9 & 2.5\% \\
AirDialogue conjunction & 15{,}245 & 240 & 1.3 & 8.6 & 2.7 & 1.9\% \\
iPDB movies \texttt{HAVING} & 10{,}267 & 162 & 3.4 & 5.3 & 1.4 & 2.2\% \\
AirDialogue \texttt{HAVING} & 4{,}928 & 78 & 9.1 & 3.1 & 1.0 & 6.1\% \\
e-commerce Q13 & 4{,}787 & 81 & 3.4 & 2.7 & 0.6 & 3.2\% \\
SemBench medical Q5 & 3{,}432 & 16 & 0.1 & 1.8 & 0.3 & 1.4\% \\
iPDB conjunctive join & 3{,}305 & 53 & 1.7 & 1.5 & 0.4 & 2.5\% \\
\bottomrule
\end{tabular}
\end{table}

\emph{Farsight's own cost.} Table~\ref{tab:overhead} gives probe, fetch, and write-back time on seven of the 47 queries that run against a deterministic oracle. Over all 47, \system{} spends 40\,s in probes, 67\,s fetching rows, and 17\,s writing back, while enriching 137{,}952 cells where Naive enriches 1{,}804{,}712. At 43.9\,ms per call, this is a median 1.5\% of the model time and at most 6.1\% (AirDialogue \texttt{HAVING}, whose probe scans 361{,}822 rows in 117\,ms per iteration). With the 3.6\,ms classifier of Appendix~\appref{app:ml}{A.2}, it is a median 19\% and at most 74\%. Each call saved costs 0.074\,ms of \system's own time. The batch size sets the trade of Section~\ref{sec:allocate}: from $B = 16$ to $1{,}024$, probe time on AirDialogue \texttt{HAVING} falls from 35.0\,s to 0.7\,s while cells rise from 4{,}640 to 6{,}144 (Appendix~\appref{app:owncost}{B.8}). Batched write-back matters at scale: on AirDialogue \texttt{HAVING}, per-cell \texttt{UPDATE}s take 4.6\,s and one \texttt{UPDATE} per batch 1.0\,s.

\emph{Requests, tokens, dollars, time.} On the three Amazon queries under the served model, \system{} makes 1{,}742 requests with 224k tokens, LOTUS 2{,}358 with 413k, and Naive 4{,}500 with 624k: \$0.013, \$0.025, and \$0.037 at a hosted 3B-class rate (\$0.06 per million tokens), and \$0.035, \$0.085, and \$0.098 at gpt-4o-mini rates. \system's prompt asks for a four-token answer, where LOTUS's default client allows 512. Sequentially, \system{} runs the three queries in 80.9\,s and Naive in 215.5\,s; with a 16-thread client, \system{} takes 18.5\,s, Naive 43.4\,s, and LOTUS's batched client 34.5\,s.

\begin{table}[t]
\centering
\caption{The two mixed-modality conjunctions under stated weights. Price: gpt-4o-mini list prices (Sept.~11, 2026), 2{,}833 tokens per low-detail image, audio at \$0.003 per minute for 10\,s clips (assumed). Sequential latency: 43.9\,ms per text call, 264\,ms per image (both measured; images on a local llava-1.6), 1.04\,s per audio clip (assumed). Q13 reads the image in two of eight conjuncts; cost-aware rows rank by price on Q13 and by latency on Q5.}
\label{tab:costweights}
\scriptsize\setlength{\tabcolsep}{3pt}\renewcommand{\arraystretch}{0.9}
\begin{tabular}{@{}llrrr@{}}
\toprule
Query & System & Cells & Price & Latency \\
\midrule
medical Q5 & Naive & 22{,}224 & \$10.35 & 242\,min \\
(audio, X-ray) & Palimpzest & 3{,}369 & \$1.69 & 58.2\,min \\
 & \system{} & 3{,}432 & \$1.72 & 57.6\,min \\
 & \system{}, cost-aware & 4{,}951 & \$2.24 & 43.4\,min \\
\midrule
e-commerce Q13 & Naive & 31{,}952 & \$3.92 & 52.7\,min \\
(text, image) & LOTUS (fused) & 3{,}994 req. & \$1.83 & 17.6\,min \\
 & Palimpzest & 6{,}509 & \$0.96 & 12.2\,min \\
 & \system{} & 4{,}787 & \$0.34 & 5.6\,min \\
 & \system{}, cost-aware & 4{,}706 & \$0.11 & 3.6\,min \\
\bottomrule
\end{tabular}
\end{table}

\emph{Mixed modalities.} Table~\ref{tab:costweights} prices the two mixed-modality conjunctions under stated weights. Rate rank ignores price; the cost-aware variant (Section~\ref{sec:allocate}) is the cheapest system on the e-commerce filter (\$0.11) and the fastest on medical Q5. Priced per request instead, with an image charged once per request that reads it, \system{} is again the cheapest system: \$0.36 against Palimpzest's \$0.99 at gpt-4o-mini prices, which count a low-detail image as 2{,}833 tokens, and \$2.05 against \$2.58 at gpt-4o prices, 85 tokens per image. Because cell counts do not depend on a price list, Table~\ref{tab:results} reports cells.

\subsection{Where the saving comes from}
\label{sec:exp-reuse-sub}
\label{sec:exp-when}
\label{sec:exp-ml}

\looseness=-1 \emph{Settlement.} Among the deciding-value rows of Table~\ref{tab:results}, the one near-tie is Amazon \texttt{HAVING} at $1.4\times$, where the deciding values are rare, the boundary case of Appendix~\appref{app:boundaries}{B.2}.

\begin{table}[t]
\centering
\caption{Cells enriched on every query of Table~\ref{tab:results} and of the SemBench e-commerce suite in which two or more virtual attributes share a probe, at each harness's seed. Rival as in Table~\ref{tab:results}. The two selective-first columns are the two attribute-name orders that break the first-iteration tie.}
\label{tab:alloc}
\scriptsize\setlength{\tabcolsep}{3pt}\renewcommand{\arraystretch}{0.9}
\begin{tabular}{@{}lrrrr@{}}
\toprule
Query & Rival & Proportional & Sel.-first & Rate rank \\
\midrule
Synthetic defect+complaint join & 5{,}426\,{\tiny P} & 1{,}210 & 967 / 967 & 991 \\
Amazon complaint $\wedge$ rating & 6{,}000\,{\tiny P} & 3{,}117 & 3{,}050 / 3{,}001 & 3{,}005 \\
SemBench medical Q5 & 3{,}369\,{\tiny Z} & 4{,}339 & 3{,}369 / 4{,}974 & 3{,}432 \\
ABCD two-conjunct filter & 5{,}184\,{\tiny P} & 2{,}858 & 2{,}877 / 2{,}645 & 2{,}653 \\
iPDB conjunctive join & 3{,}220\,{\tiny i} & 50{,}213 & 3{,}273 / 3{,}273 & 3{,}305 \\
e-commerce Q1 & 7{,}988\,{\tiny P} & 4{,}139 & 4{,}065 / 4{,}034 & 4{,}068 \\
e-commerce Q2 & 11{,}982\,{\tiny P} & 4{,}246 & 4{,}177 / 4{,}107 & 4{,}138 \\
e-commerce Q5 (= Q6) & 7{,}988\,{\tiny P} & 6{,}924 & 5{,}938 / 7{,}902 & 5{,}957 \\
e-commerce Q7 & 2{,}900\,{\tiny P} & 2{,}900 & 2{,}900 / 2{,}900 & 2{,}900 \\
e-commerce Q10 & 19{,}602\,{\tiny P} & 12{,}167 & 17{,}272 / 8{,}188 & 8{,}231 \\
e-commerce Q11 & 54{,}097\,{\tiny P} & 24{,}440 & 36{,}923 / 17{,}700 & 16{,}406 \\
e-commerce Q12 & 7{,}988\,{\tiny P} & 6{,}195 & 4{,}395 / 7{,}988 & 4{,}425 \\
e-commerce Q13 & 6{,}509\,{\tiny Z} & 6{,}086 & 5{,}203 / 4{,}585 & 4{,}787 \\
e-commerce Q14 & 76\,{\tiny P} & 70 & 49 / 44 & 70 \\
\bottomrule
\end{tabular}
\end{table}

\looseness=-1 \emph{Conjunctions compound.} The co-predicate guard drops a row from every conjunct's probe the moment one materialized conjunct fails, which saves 50\% on the Amazon two-attribute query (Table~\ref{tab:results}, Appendix~\appref{app:ml}{A.2}) and 85\% on the eight-conjunct e-commerce filter, and gives 991 cells against OperatorPipeline's 5{,}426 on the defect+complaint join.

\emph{Allocation.} How much the guard saves depends on which attribute is enriched first. Table~\ref{tab:alloc} lists every query of Table~\ref{tab:results} and of the e-commerce suite in which two or more attributes share a probe. Selective-first gives the batch to the smallest probe. On 12 of the 14 rows the smallest probes start tied, so its first choice is a tie-break by name, and the table shows both tie orders. On medical Q5 they reproduce Palimpzest's two filter orders exactly.

Rate rank (Section~\ref{sec:allocate}) needs no such choice. It is within 63 cells of the better selective-first order on 11 rows, ties on Q7, beats both orders on Q11, and is 202 cells above the better order on Q13. Unlike selective-first's, its count moves with the sampling seed. Over seeds 0 to 4, it stays within 15 cells on 9 of the 14 rows but spans 4{,}320 to 4{,}859 on Q13, 8{,}233 to 8{,}553 on Q10, and 16{,}550 to 17{,}310 on Q11, still below both selective-first orders there (Appendix~\appref{app:allocation}{B.7}). On the seven other multi-attribute queries, every allocator lands within 50 cells of the others.

\emph{Distance from the certificate.} The certificate column of Table~\ref{tab:results} shows how far each query is from the lowest possible cost. A certificate is the fewest cells whose final values prove the answer under the declared bounds the probes read. Any lossless strategy that knows only those bounds must read a set of cells that proves its answer, so none can pay less. We compute the certificate on the fully enriched state with one formula per query type. For a conjunction it is one failing cell per excluded row plus the cells of the answer rows; for \texttt{HAVING}, the members that force each group's outcome; for \texttt{DISTINCT}, one cell per domain value.

Ties, projected floors, and decomposed joins match the certificate. The single-table conjunctions are within 0.1 to 3\% of it, except e-commerce Q13 at 17\%. The two joins with a co-predicate are 26\% above it on the synthetic join and 4.5\% on iPDB's. The rest of the gap falls on \texttt{TOP-K}, \texttt{DISTINCT}, and \texttt{HAVING}, where it is the price of not knowing values before computing them. \texttt{DISTINCT} needs one cell per domain value, but the loop pays whole batches (192 against 5 on AirDialogue). On AirDialogue \texttt{HAVING}, every group clears its threshold by far, so the certificate holds 2{,}424 cells against 4{,}928 enriched.

\emph{Decomposition makes the join linear.} On the movie pairs a decomposed join makes $255\times$ fewer calls on one film and $1999\times$ over all films, and still $61\times$ when the pair system compares only reviews of the same film. On BioDEX, for $|P|$ papers and $|L|$ reaction labels, the naive pair join calls the model $|P|\,|L|$ times. LOTUS's top-$K$ retrieval calls it $|P| K$ times and loses any true match outside the top $K$. The decomposition extracts once per paper.

The conformance check of Section~\ref{sec:decomp} shows where the factored form and the direct pair question differ, and gold labels show which one is right more often. On the movie pairs the factored form is more accurate. The two forms disagree on 45.4\% of 500 pairs of the most-reviewed film. SemBench's gold pair label compares two gold per-review labels. Against it, the direct question (do two reviews express opposite sentiment?) is right on 53.2\% of pairs, and the factored form, which compares two per-review labels in SQL, on 70.2\%. Across all films the figures are 63.0\% and 75.0\%. The model's per-review labels are 87.6\% accurate.

On BioDEX the direct question is more accurate but costs far more. The forms disagree on 14\% of a stratified sample of 500 pairs. Asked per (paper, reaction) pair, the model recalls 30\% of gold reactions at precision 0.99, against 8.4\% at 0.95 for the per-paper extraction. The per-pair form costs 62{,}400 calls against 150. Over the full task, the factored form scores F1 0.132 at 150 calls and LOTUS's join 0.103 at 3{,}000. Recall is low for every method because BioDEX's expert-coded labels rarely appear verbatim in the text (Appendix~\appref{app:conformance}{A.8}).

\looseness=-1 \emph{Reuse across queries.} Run in sequence on one engine, the eleven distinct e-commerce queries cost 25.0\% fewer cells than when run cold in the benchmark's order and 19.8\% fewer in reverse; the five synthetic queries save 30.2\% and 35.4\%, and the five distinct iPDB queries only 2.7\% and 1.4\%, since they mostly read different cells. Across our benchmarks, 64 declared attributes serve 67 queries and 34 of them serve two or more.

\looseness=-1 \emph{Data size.} We scale the synthetic workload with TPC-H's generator from 5{,}048 to 7.5 million virtual cells. \texttt{DISTINCT} costs 64 cells at both ends, and \texttt{TOP-K}'s cells grow $50\times$ for $446\times$ more data. Selection and the joins keep a constant fraction of Naive at every size. A \texttt{HAVING} whose deciding value is rare needs nearly every cell at both sizes where it finished. The necessary set grows with the answer rather than with the data (Appendix~\appref{app:tpch}{B.9}). Appendix~\appref{app:experiments}{B} gives four more sweeps: savings grow with the fraction of cells materialized in advance (\appref{app:warmcache}{B.1}); \texttt{DISTINCT} stays at one batch across seeds and needs a median of 96 cells under a 90/9.5/0.5\% skew (\appref{app:distinct-robust}{B.4}); dynamic re-probing never enriches more than a one-shot probe (\appref{app:static-dynamic}{B.5}); join savings rise from 54\% to 98\% as a real predicate on the other side tightens (\appref{app:scaling}{B.6}).

\subsection{Declaration, staleness, and domains}
\label{sec:exp-domains}

\emph{Declaring in session.} An attribute can be declared in the middle of a session in milliseconds. On the synthetic workload, we first ran a selection query, which materialized \texttt{NEGATIVITY} on 925 rows. We then declared \texttt{DEFECT\_LEVEL}, the other attribute of the synthetic join, in 1.3\,ms. The defect-and-complaint join that follows enriches 874 cells in 16 iterations, against 991 cold. On a 20{,}000-dialogue slice of AirDialogue, declaring \texttt{STATUS} after a \texttt{HAVING} query takes 1.1\,ms (4.5\,ms on all 361{,}822 rows). The \texttt{DISTINCT} over \texttt{STATUS} that follows costs 896 cells against 40{,}000 under full enrichment. Both runs are lossless and match, cell for cell, a run whose schema declared the attribute in advance.

The declarations are short. Our harnesses declare every virtual attribute at 23 code sites that together take 73 of 3{,}950 lines, each a name, a domain, and a function reference. One carries a prompt (19 words), and the other 22 call gold labels or trained classifiers. LOTUS needs a natural-language expression per operator per program (6 to 51 words), and Palimpzest a typed schema plus a filter string per predicate in every program. Running a new predicate directly, without a declaration, costs the Naive column of Table~\ref{tab:results}.

\emph{Staleness.} On the synthetic join (991 cells cold), updating 1\%, 5\%, and 20\% of the rows and invalidating the cells that read them (Section~\ref{sec:persistence}) makes the next run cost 3, 18, and 65 cells; without invalidation that run costs nothing but returns an answer wrong by 2 and 5 rows at 5\% and 20\%. A revised function resets its column through the version tag in 3.4\,ms: the join then costs 437 cells, 44\% of cold, since the untouched attribute still prunes, and the \texttt{HAVING} query its full cold cost. Without the tag, the same rerun costs nothing and returns the old function's answer.

\emph{Mis-declared domains.} We declared a domain that omits one value and ran the \texttt{DISTINCT} queries over ten seeds. When the omitted value is common, all 70 runs stopped with the domain error after at most 25 cells; after widening, the reruns cost a median of 65 to 68.5 cells against 64 with the right domain, every answer equal to full enrichment's. When the value is rare (0.5\% of rows), 33 of 50 runs returned an answer without it and no error. The audit of Section~\ref{sec:impl-probe} catches 0 to 25\% of these silent runs at $k = 16$, 0 to 40\% at $k = 64$, and 80 to 88\% at $k = 256$ (Appendix~\appref{app:declare}{B.10}).

\emph{Model quality.} Pruning changes no answer, but a model can be wrong, and that affects every lossless system equally. Against gold labels, the AG News classifier is 0.832 accurate (F1 0.831) and the 20 Newsgroups classifier 0.676 (F1 0.666); both distinct-topic answers match gold. The Amazon complaint classifier is 0.861 accurate but finds only 0.087 of the complaints, so the complaint-count answer has precision 1.0 and recall 0.041.

\section{Related Work}
\label{sec:rel_work}
\paragraph{Semantic operators.}
\looseness=-1 LOTUS~\cite{patel2024lotus}, Palimpzest~\cite{liu2025palimpzest}, DocETL~\cite{shankar2024docetl}, and SUQL~\cite{liu2024suql} expose LLM-backed computation through new operator algebras (Appendix~\appref{app:relwork}{C}); LOTUS and Palimpzest cut cost inside each operator through proxy cascades and plan search. \system{} extends the schema instead: the analyst writes plain SQL, enrichment necessity is derived from relational structure, and the answer is lossless, not bounded by a proxy or quality budget; the probes prune on the conjunctive monotone fragment (Theorem~\ref{thm:lossless}).

\paragraph{LLM predicates in the engine.}
iPDB~\cite{kumarasinghe2026ipdb} extends DuckDB with a relational \texttt{predict} operator, in-executor optimizations, and an LLM-driven decomposition of binary predicates derived per query at plan time. FDJ~\cite{zeighami2026fdj} also has an LLM propose per-row features, but uses them only to prune candidate pairs before the model judges each survivor, under a statistical recall guarantee against the original predicate; \system's decomposition (Section~\ref{sec:binary}) is committed once as schema and probed losslessly; it is checked on a sample at declaration, and its per-row values persist for later queries. ThalamusDB~\cite{jo2024thalamusdb} and approximate query processing~\cite{agarwal2013blinkdb,hellerstein1997online} trade exactness for latency under error bounds.

\paragraph{Lazy enrichment and on-demand cleaning.}
\looseness=-1 Query-driven enrichment has a long thread: EnrichDB~\cite{ghosh2022enrichmentcase,ghosh2022jenner} invokes schema-resident enrichment from SQL at query time under a cost-based planner; ImputeDB~\cite{cambronero2017imputedb} integrates imputation into query plans; ActiveClean~\cite{krishnan2016activeclean} and BoostClean~\cite{krishnan2017boostclean} drive cleaning by downstream model accuracy; ZIP~\cite{lin2024zip}, after QUIP~\cite{lin2022quip}, defers imputation through outer-join encoding. \system{} uses no cost model or imputation plan. It derives a plain-SQL probe that returns the cells the query depends on, for \texttt{GROUP BY}~/~\texttt{HAVING}, TOP-K, and DISTINCT as well as SPJ queries, and stores each model output as the cell's value.

\paragraph{Classical query-optimization primitives.}
\looseness=-1 The settlement tests adapt aggregate pushdown~\cite{yan1994eager,chaudhuri1996aggregate}; TOP-K thresholding adapts Fagin's threshold family~\cite{fagin1996threshold,fagin1999combining}; the join closure adapts Yannakakis semi-join reduction~\cite{yannakakis1981algorithms}. Ordering expensive predicates goes back to predicate migration~\cite{hellerstein1993predicate}, and MauveDB~\cite{deshpande2006mauvedb} put model outputs behind relational views, materialized eagerly.

\paragraph{Systems we do not run.}ThalamusDB's approximate answers make its cell count for a given output incomparable with a lossless one. SUQL's primitives, \texttt{SUMMARY} and \texttt{ANSWER}, produce free text over unbounded domains, which no settlement rule can use, and its optimization evaluates them on the rows that survive the structured predicates, the pushdown that OperatorPipeline and the Ties band of Table~\ref{tab:results} already measure. DocETL rewrites document map-reduce pipelines to improve output quality, not call count, and has no relational schema over which to declare a virtual column.

\section{Conclusions}
\label{sec:conclusion}

\looseness=-1 We have presented \system: middleware for SQL over attributes computed on demand by LLMs, ML models, or external APIs, lossless by construction and pruning on the conjunctive monotone fragment (Theorem~\ref{thm:lossless}). The central observation is that semantic operators do not require a new algebra. They can be schema, and the necessity filter can be plain SQL that any standard engine plans and runs.

\paragraph{Limitations and future work}
\label{sec:nonmono}
\looseness=-2 Outside the fragment, \system{} prunes no more than real-predicate pushdown does but never returns a wrong answer (Section~\ref{sec:notation}, Table~\ref{tab:results}). The guarantee assumes honest enrichment functions, ones whose values lie in the declared domain (Section~\ref{sec:notation}). A virtual attribute must be declared before a query can use it, and revising its function defines a new schema version whose stale cells are reset (Section~\ref{sec:persistence}). Next steps: pruning for non-monotone SQL, nested queries, outer joins, relation-valued attributes, and blocking for matching joins.

\begin{acks}
This work was supported by NSF awards 2133391, 2245372, 2420846, 2509680, and 2536802, by Army Research Office (ARO) award W911NF-24-2-0114, and by HPI@UCI. The views and opinions presented herein are those of the authors and do not necessarily represent the views of ARO or its components.
\end{acks}

\bibliographystyle{ACM-Reference-Format}
\bibliography{references}

\clearpage
\appendix
\section{Experimental Detail}
\label{app:expdetail}

This appendix carries the per-dataset detail behind Table~\ref{tab:results} and the bar-chart views of the same numbers.

The modeled strategies of Section~\ref{sec:exp-setup} in full. \emph{Offline} enriches every virtual cell before the query runs; it is the ground truth every exact answer is checked against, and its count is the size of the full column set. \emph{Naive} enriches every referenced cell on the rows the query scans, the cost of treating the model as a plain function called wherever a virtual column is read. \emph{OperatorPipeline} models the execution strategy of semantic-operator systems: operator ordering gives it relation-local real-predicate pushdown, so it never enriches a row a pushed real filter has already excluded, but it has no join closure, no pruning by a deciding value, and no \texttt{DISTINCT} or co-predicate pruning; on conjunctions it charges every conjunct on every locally-filtered row, an upper bound for the class, and on the two SemBench conjunctions we report measured Palimpzest instead.

\subsection{Amazon Reviews with a served model}
\begin{figure}[t]
\centering
\includegraphics[width=\linewidth]{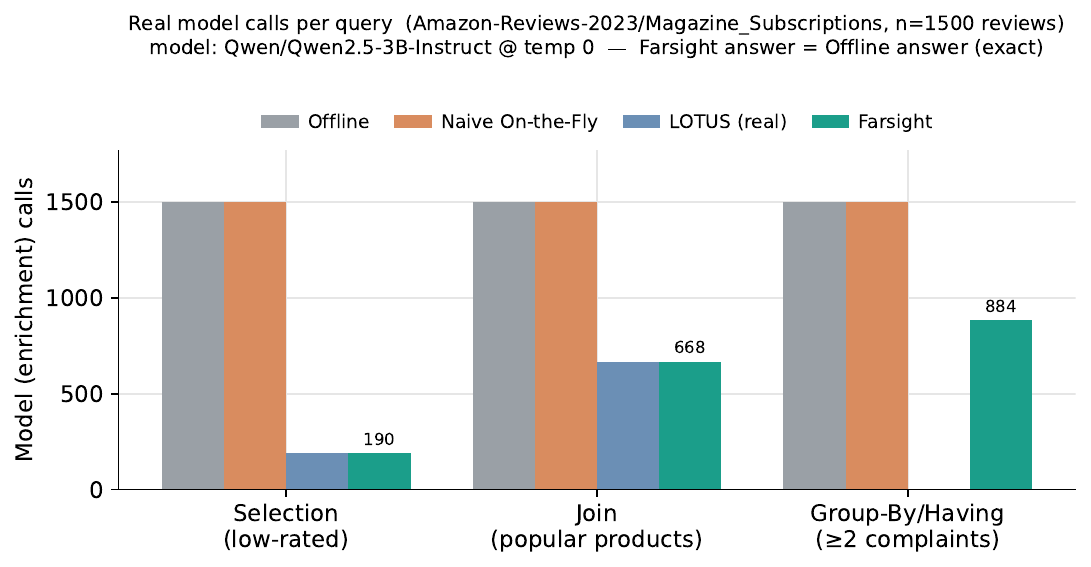}
\caption{Real model calls on Amazon reviews with \texttt{Qwen2.5-3B-Instruct} at temperature 0. \system{} returns the exact answer. Real LOTUS matches it on the flat queries; this run has no LOTUS bar on the aggregate, where the served-cost rerun of Table~\ref{tab:served-cost} measures the full 1{,}500 calls.}
\label{fig:exp-real}
\end{figure}

We repeat the evaluation on real text with a real model and no mock. The dataset is Amazon Reviews 2023 (Magazine Subscriptions): 1500 reviews joined to 628 products on \texttt{product\_id}. The virtual attribute \texttt{is\_complaint} asks whether a review describes a defect or a failure, and it is computed by \texttt{Qwen2.5-3B-Instruct} served locally with vLLM at temperature 0. Figure~\ref{fig:exp-real} reports the model calls each strategy makes.

\system{} makes far fewer calls than enriching the column: 190 against 1500 on the low-rated selection, 668 on the popular-products join, and 884 on the per-product complaint count. This 1{,}500-review slice is a separate run from the 3{,}000-review ML-oracle complaint count of Table~\ref{tab:results} (2{,}144); the two differ in slice and oracle, not in charging.

We run the real LOTUS system against the same model and data. On the flat queries LOTUS matches \system{}, 190 and 668, because its operator ordering performs the same real-predicate pushdown. \system{}'s call advantage appears on \texttt{GROUP BY}~/~\texttt{HAVING}, where the operator algebra offers no early stop over per-row labels (\texttt{sem\_agg} computes every member): the pruning rule settles each group from the calls already made.

Wall-clock is model-dominated. Over the 1{,}500 timed calls the mean call latency is 43.9\,ms; real LOTUS on the same server spends 5.9\,s on its 190 selection calls and 8.5\,s on its 668 join calls (31 and 13\,ms per call: its client batches requests where our prototype calls sequentially, an enrichment-layer choice that composes with pruning); and the trained-classifier study below times each strategy cold, 8.0\,s against 12.6\,s at 3.6\,ms per call (Figure~\ref{fig:exp-ml}). Every second here is model seconds: the systems differ in how many cells they buy, not in what a cell costs, so wall-clock follows cells enriched. Fusing $k$ conjuncts into one request reduces the request count, not the work: the request carries every conjunct's text, so it slows as $k$ grows, and its verdict is still one bit.

\emph{Requests, tokens, and time under a served model.} We repeated the three queries on a fresh vLLM server with a fresh model cache per configuration (Table~\ref{tab:served-cost}). Requests equal cells on every row. \system{} sends fewer tokens per request than LOTUS because its prompt asks for a four-token answer, where LOTUS's default client allows 512. The sequential client measures 44.8 to 46.2\,ms per call (p50 44.4 to 45.5\,ms, p95 49.9 to 52.3\,ms), reproducing the 43.9\,ms above, and a 16-thread client 8.3 to 9.9\,ms per call. With the batched \texttt{UPDATE}, \system's write-back per query is 0.026, 0.101, and 0.126\,s, against 0.294, 1.025, and 1.290\,s with one \texttt{UPDATE} per cell. Under the 16-thread client, the model's own labels change on 0.2 to 1\% of cells between fresh runs (batched decoding), so both Naive and \system{} then differ from Offline; every sequential run matches on every cell, and under the paper's protocol, one committed value per cell shared across strategies, the threaded \system{} runs are exact on all three queries.

\begin{table}[t]
\centering
\caption{Requests and tokens on the Amazon slice under the served model (vLLM, Qwen2.5-3B-Instruct, temperature 0).}
\label{tab:served-cost}
\footnotesize\setlength{\tabcolsep}{3pt}
\begin{tabular}{@{}lrrr@{}}
\toprule
Query & Naive & \system{} & LOTUS \\
\midrule
low-rated selection & 1{,}500 / 208{,}006 & 190 / 27{,}870 & 190 / 43{,}594 \\
popular-products join & 1{,}500 / 208{,}006 & 668 / 81{,}245 & 668 / 105{,}807 \\
per-product complaint count & 1{,}500 / 208{,}006 & 884 / 114{,}502 & 1{,}500 / 263{,}503 \\
\midrule
total & 4{,}500 / 624{,}018 & 1{,}742 / 223{,}617 & 2{,}358 / 412{,}904 \\
\bottomrule
\end{tabular}
\end{table}

\subsection{ML oracles: Amazon, AG News, 20 Newsgroups}
\label{app:ml}
\begin{figure*}[t]
\centering
\includegraphics[width=\textwidth]{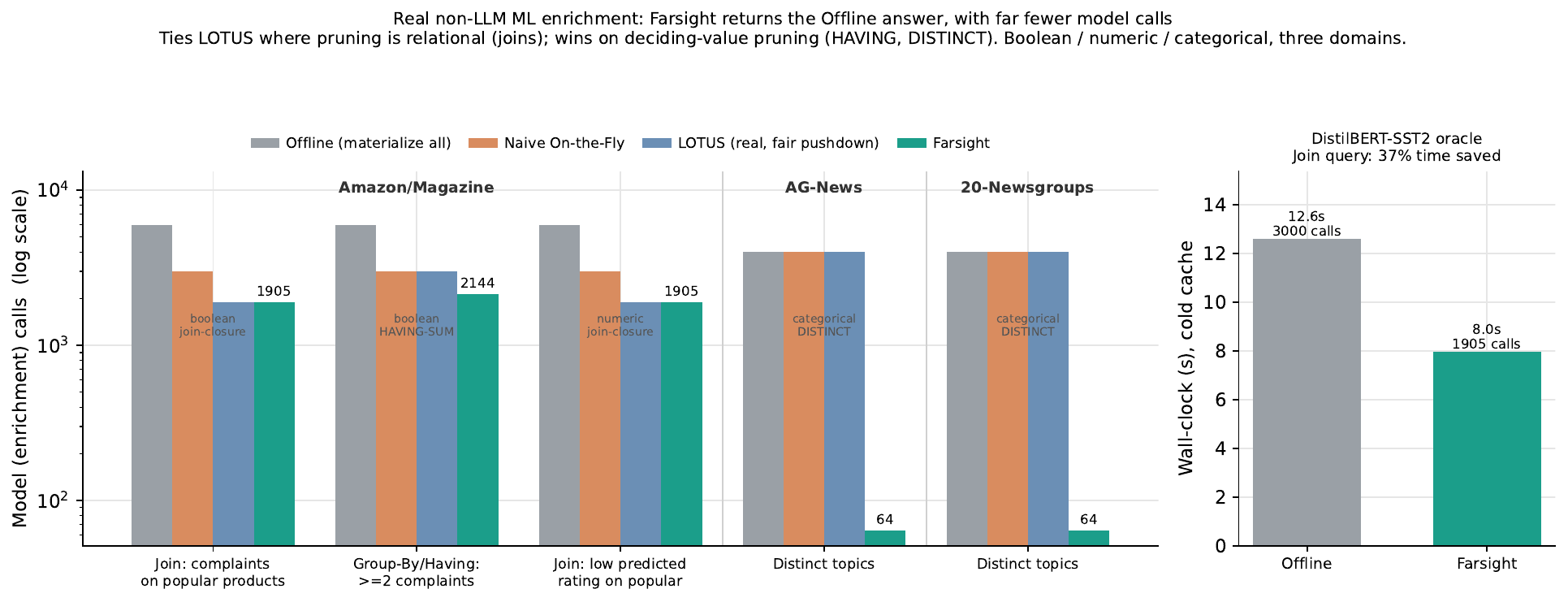}
\caption{ML-oracle enrichment, one trained model per attribute. LOTUS with the fair pushdown, counted on a 600-row slice and scaled, ties \system{} on the joins and is beaten on \texttt{HAVING} and \texttt{DISTINCT}. Right: with a DistilBERT oracle, pruned calls are pruned wall-clock.}
\label{fig:exp-ml}
\end{figure*}

The probe-and-prune machinery runs unchanged when a virtual attribute is computed by an ordinary trained model. We show this on three public datasets, three attribute types, and two model families, with no language model in the loop. Each model is trained on a split disjoint from the rows it later enriches, and prediction is deterministic, so a cell is a true function of its input and losslessness is well defined. Because every strategy reads the same oracle, we clear the per-cell cache before each strategy and time it cold, so each one pays its real enrichment cost. Figure~\ref{fig:exp-ml} reports the calls.

The datasets cover three attribute types and three pruning rules. On Amazon Reviews (Magazine Subscriptions, 3000 reviews joined to 1075 products) a logistic-regression classifier over the review text computes the boolean \texttt{is\_complaint}, and a ridge regressor computes the numeric \texttt{pred\_rating} with held-out error 0.75 stars. On AG News (4000 articles) and 20~Newsgroups (4000 documents) a multiclass classifier computes a categorical \texttt{topic} over a domain of four and twenty classes. The boolean and numeric joins exercise join closure, the per-product complaint count exercises the SUM settlement rule, and the topic queries exercise the DISTINCT settlement rule.

\system{} returns the Offline answer on every query, and the saving tracks the structure. The categorical DISTINCT is the sharpest result in the paper: once the materialized cells cover all four or twenty topics, every remaining cell is redundant, so \system{} makes 64 calls against 4000 for the full column. On the boolean join it makes 1905 calls against 3000, and on the per-product complaint count 2144 against 3000. When the query conjoins two virtual attributes, the co-predicate rule of Section~\ref{sec:nf-closure} prunes each attribute on the rows the other already excluded: on \texttt{is\_complaint = 1 AND pred\_rating <= 2} over the same 3000 reviews it cuts calls from 6{,}000 to 3{,}005, a 50\% reduction (3{,}117 under proportional allocation), at the same exact answer.

We run the real LOTUS system on the same queries. LOTUS has no non-language-model path, so the apples-to-apples quantity is the number of per-row model calls, the work each system issues. We give LOTUS the fair pushdown a competent user writes, a relational join and filter before the semantic operator, so it labels only surviving rows, and we count its calls by instrumenting its model client on a 600-row slice, where it makes one call per row, and scale the count to the full data. On the join queries LOTUS ties \system{} at 1905, because the surviving set is a relational predicate it can push. \system{}'s advantage is exactly the deciding-value pruning that is not a relational predicate. On the per-product count LOTUS labels every review, 3000, where \system{} settles decided groups at 2144. On DISTINCT LOTUS labels every document, 4000, where \system{} stops once the domain is covered, at 64.

The saved calls are saved time on a model that is actually expensive. With a DistilBERT sentiment classifier on the GPU as the \texttt{is\_complaint} oracle, the join query runs Offline in 12.6\,s and \system{} in 8.0\,s on a cold cache, the same exact answer with 37\% less time. Each call costs about 3.6\,ms, so the gap widens with the model.

\begin{figure}[t]
\centering
\includegraphics[width=\linewidth]{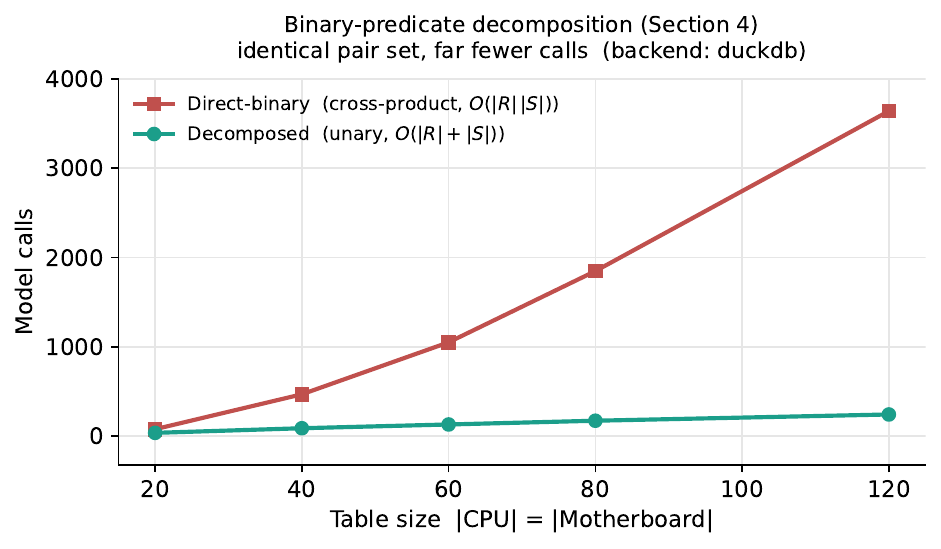}
\caption{Direct evaluation of \texttt{compatible} costs a model call per pair ($O(|R||S|)$); the unary decomposition costs one extraction per row ($O(|R|+|S|)$). Both return the same pairs.}
\label{fig:exp-binary}
\end{figure}

\subsection{BioDEX}
LOTUS's headline join task is BioDEX, extreme multi-label classification of adverse drug reactions, which it expresses as a semantic join between papers and a set of reaction labels. \system{}'s decomposition (Section~\ref{sec:binary}) rewrites the binary predicate \texttt{reports(paper, reaction)} into a unary attribute that extracts a paper's reactions once, $O(|P|)$, then joins relationally with no further model calls, and the join is exact.

\begin{figure}[t]
\centering
\includegraphics[width=\linewidth]{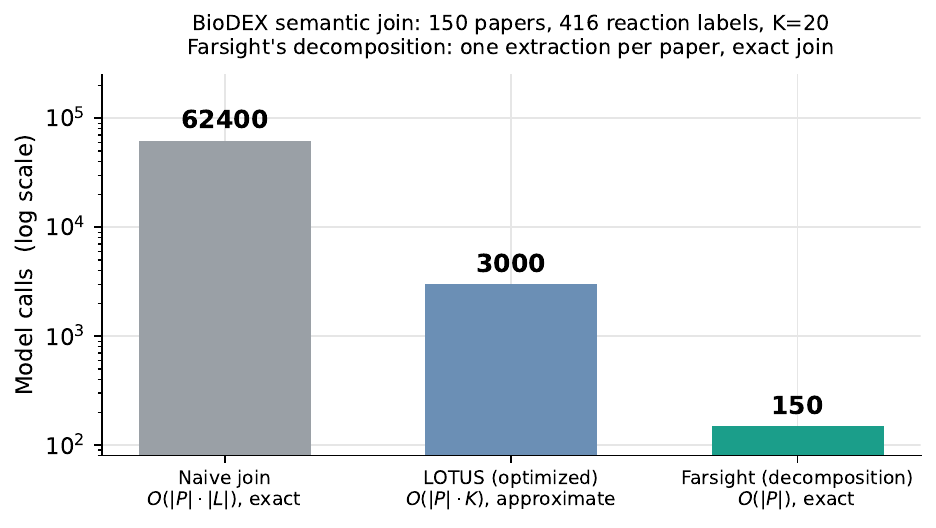}
\caption{LOTUS's BioDEX join (150 papers, 416 labels, same model and retriever). Decomposition extracts once per paper: $20\times$ fewer calls than LOTUS's top-$K$ join, $416\times$ fewer than naive.}
\label{fig:exp-biodex}
\end{figure}

We run all three on 150 BioDEX papers with 416 distinct reaction labels, under the same served model and LOTUS's own retriever (\texttt{e5-base-v2}, $K = 20$). Figure~\ref{fig:exp-biodex} reports the measured model calls. The naive join would issue 62{,}400; real LOTUS issues 3{,}000; \system{} issues 150, one extraction per paper. The result holds at larger scale: on 300 papers with 691 reaction labels the naive join would issue 207{,}300 calls, real LOTUS issues 6{,}000, and \system{} issues 300.

One caveat on absolute quality. BioDEX reaction labels are coded by experts from full safety reports, and only a small fraction appear verbatim in the paper text, so with a small served model the extraction recall is low for every method here. The decomposition's call advantage is structural and independent of the model; Appendix~\ref{app:conformance} reports answer quality for each form.

\subsection{The SemBench suite}
SemBench~\cite{lao2025sembench} is a benchmark for semantic query engines that also evaluates LOTUS~\cite{patel2024lotus} and Palimpzest~\cite{liu2025palimpzest}. We evaluate four SemBench scenarios with gold-labeled base tables: e-commerce, wildlife, movie, and medical. Every query we run, including the cases that fall outside the conjunctive monotone fragment, is lossless and never issues more model calls than the operator-pipeline baseline. Throughout, the dataset's own gold labels serve as a deterministic oracle, so the call counts are structural and isolated from any model's quality; every \system{} answer is asserted equal to Offline and to the benchmark's gold SQL executed over the fully labeled tables. In all we execute and assert 41 gold-SQL queries: e-commerce 14, wildlife 10, movie 10, and medical 7 (medical Q8--Q10 are natural-language skin-mole tasks with no gold SQL to assert against).

\emph{Medical (conjunctive pruning).} The medical scenario diagnoses patients from chest X-rays, lung sounds, and symptom text, and its gold query~Q5 conjoins two semantic predicates: never-smokers whose lung audio is abnormal \emph{and} whose chest X-ray is abnormal. On the 11{,}112 patients (3{,}337 never-smokers), a semantic-operator pipeline pushes the real never-smoker filter and then diagnoses both modalities for every never-smoker: 6{,}674 calls. \system{}'s co-predicate rule (Section~\ref{sec:nf-closure}) drops a patient from both diagnoses the moment either modality is materialized as normal, so it issues 3{,}432 calls under rate rank, 49\% fewer, at the same exact answer. The schedule matters here: proportional allocation pays 4{,}339, and the two selective-first orders 3{,}369 and 4{,}974 (Table~\ref{tab:alloc}); the answer is exact under every schedule. The other six gold queries land where the fragment predicts. The two real-and-virtual conjunctions prune by pushdown alone: Q2 issues 7{,}792 calls and Q3 issues 2{,}842 against Naive's 11{,}112, tying the pipeline. The single-filter and AVG queries are structural floors: Q1, Q4, and Q7 each enrich all 11{,}112 cells, every cell necessary. The disjunctive Q6 falls outside the fragment, so \system{} enriches all 44{,}448 referenced cells exactly as Naive does, a lossless tie.

\emph{Wildlife (deciding-value pruning).} The wildlife scenario asks which cities' camera traps and audio stations observed which species. Its city-membership queries are decided-group HAVING queries in disguise: a city qualifies the moment one sighting is materialized, so \texttt{GROUP BY city HAVING MAX(is\_zebra) > 0} settles each city at the first sighting that decides it. On the zebra-and-impala intersection (Q7) \system{} makes 180 calls where per-row labeling makes 400, 55\% fewer; rewritten as \texttt{HAVING MAX} queries (Q3v and Q10v), the city-of-zebras membership drops from 200 to 116 cells and the per-station variant from 200 to 158; written as the benchmark's argmax, the same questions fall outside the fragment and cost 200 (Table~\ref{tab:results}, Fallback band). The floors are equally visible: proving a species \emph{absent} from every city costs the full relation, the bare \texttt{COUNT} queries need every cell by necessity, and the anti-join query (\texttt{NOT EXISTS}, Q6) is outside the monotone fragment, so \system{} materializes every referenced cell exactly as Naive (266 calls each) and evaluates the anti-join relationally: a lossless tie, never worse than the baseline.

\emph{Movie (decomposition at benchmark scale).} The movie scenario's pair queries ask for same-sentiment and opposite-sentiment review pairs of one film, a semantic self-join. A semantic-operator system evaluates the pair predicate per candidate pair: 65{,}280 model calls for the most-reviewed film's 256 reviews. \system{}'s decomposition computes each review's sentiment once, 256 calls, and the pair condition becomes a relational join over materialized values: $255\times$ fewer calls, exact. The scenario's single-film selection queries are ties by design, every pushdown system prunes to the same 120 reviews, and we report them as such. Figure~\ref{fig:exp-binary} isolates the same comparison on a controlled \texttt{compatible} join: at the largest instance, evaluating the predicate per pair costs 3{,}640 calls where the decomposition's per-row extraction costs 242, and both return the same pairs.

\emph{E-commerce (conjunctions everywhere).} Twelve of the fourteen e-commerce gold queries fall in the fragment, and most conjoin several virtual attributes of one product, the co-predicate regime. The eight-conjunct Q13 drops from 31{,}952 pipeline calls to 4{,}787 (85\% fewer); the three-conjunct Q2 from 11{,}982 to 4{,}138; the four-relation brand-chain join Q11 from 54{,}097 to 16{,}406. Two queries return full per-product attribute maps and are structural floors (every cell is the answer), and one is decided by its real price filter alone (\system{} ties the pipeline at 2{,}900). The two binary semantic joins, Q8 (text-to-image ``fits description'') and Q9 (image self-join, ``same object''), run through the per-pair evaluation of Section~\ref{sec:binary-fallback} at one model call per post-real-filter survivor pair: 115{,}826 and 25{,}600 calls, tying the operator pipeline and far below the naive all-pairs join at 15{,}952{,}036. All are reported plainly.

\subsection{iPDB SemanticMovies}
iPDB~\cite{kumarasinghe2026ipdb} is the closest system in spirit, semantic SQL inside DuckDB, so we run its own SemanticMovies benchmark (842{,}594 tuples across seven IMDB-derived tables, gold labels for language, genre, and sentiment shipped in the dump) with iPDB built from source and measured against a gold-label counting stub under its default configuration, dedup and multi-row marshaling on. \system's answers are exact. iPDB's are not on five queries (0 rows against 1 on the Titanic join, 21 against 20 on its Star Trek variant, 86 against 91 on FV1, 183 against 185 on FV2, 2{,}272 against 2{,}409 on FV3), so we compare what each pays, not what each returns.

The result splits cleanly by mechanism. Where the plan alone decides the necessary set, the two agree: on the selective Titanic join both collapse 91{,}763 candidates to a handful (iPDB 10 tuples, \system{} 12 cells). Where the win needs the deciding-value pruning, which iPDB does not have, \system{} is far ahead: the per-publication HAVING settles at 623 cells against 26{,}839 tuples ($43\times$), the per-movie variant at 10{,}267 against 83{,}553 ($8\times$). Where the query is a structural floor, projecting \texttt{lang} for all 5{,}000 movies, the cell sets are identical and iPDB's advantage is pricing, not pruning: it sends 4{,}945 post-dedup tuples in 311 batched requests where our prototype makes 5{,}000 per-cell calls. Dedup and marshaling are enrichment-layer optimizations, licensed by the same per-cell caching we assume, and compose with necessity pruning rather than competing with it.

The conjunctive join (\texttt{lang = 'Hindi' AND is\_negative}, FV1) shows why allocation matters. Rate rank, the default, pays 3{,}305 calls in 53 iterations (3{,}040 on \texttt{lang}, 265 on \texttt{is\_negative}) against iPDB's cost-ordered 3{,}220. Proportional allocation (Equation~\ref{eq:allocate}) pays 50{,}213 in 786 iterations. Its probes are right, and each cell it bought was necessary when it was bought, but it gives most of each batch to the large \texttt{is\_negative} probe and starves the small, selective \texttt{lang} conjunct whose failures release the large side, so necessity is bought before it is revoked, the redundancy in hindsight of Section~\ref{sec:soundness}. Selective-first pays 3{,}273 (Table~\ref{tab:alloc}). Four of iPDB's seven benchmark queries do not run in \system{} as written: one ends in \texttt{LIMIT} without \texttt{ORDER BY} (we run it without the \texttt{LIMIT}), one asks for a free-text summary per director, one generates a relation from the model, and one joins over a poster column missing from the public dump.

\subsection{Palimpzest}

Palimpzest v1.5.3 runs in its default configuration (pareto optimizer, MaxQuality policy, parallel execution, caching and all default operator flags) with its OpenAI-style client routed to a local counting stub that answers every semantic filter and convert deterministically from the dataset's gold labels and counts requests and input records; the optimizer ran no sentinel sampling and chose single-model plans, so counts are clean one-call-per-record figures, and every answer matched the gold answer exactly. With a gold-label validator, sentinel sampling runs (its MAB strategy) with a perfect, free quality signal. On medical Q5 it then pays 3{,}469 in the written order (100 sentinel calls plus 3{,}369) and 5{,}076 reversed, and 8{,}489 to 10{,}381 once its default critique-and-refine operators run (three calls per record). The optimizer never reorders the two filters: its default policy orders plans by quality first, and sentinel sampling samples operator variants, not filter orders. Cheap real predicates run as non-LLM filters, which the optimizer pushes down. One granularity note: cost counts cells, one conjunct per row. SemBench's own Palimpzest dialect phrases the eight-conjunct e-commerce query as a single combined filter, one request per product, but all eight conjuncts are evaluated on every product, 31{,}952 cells, forgoing the cascade's short-circuit (6{,}509) and leaving no per-attribute value to reuse. Per query: medical Q5 at 3{,}369 (the 3{,}337 never-smokers through the first filter, its 32 survivors through the second; written in reverse order the same program pays 4{,}974); e-commerce Q13 at 6{,}509 (the per-filter survivor cascade over 3{,}994 products); AG News DISTINCT at 4{,}000 (no early stop exists for saturation); an ABCD HAVING threshold at 10{,}042 via per-record conversion plus relational aggregation (Palimpzest has no HAVING-style semantic aggregate, so the program is written the way its user would write it); and the ABCD pushdown tie at 2{,}592. One price note: every measured system is charged calls to the same served model, so per-call price divides out of every ratio in Table~\ref{tab:results}; against a rival running a model $k\times$ cheaper per call, \system{} wins on dollars exactly when its call ratio exceeds $k$, so each row's ratio is the price multiple it tolerates.

\subsection{Synthetic mechanism breakdown}
\begin{figure}[t]
\centering
\includegraphics[width=\linewidth]{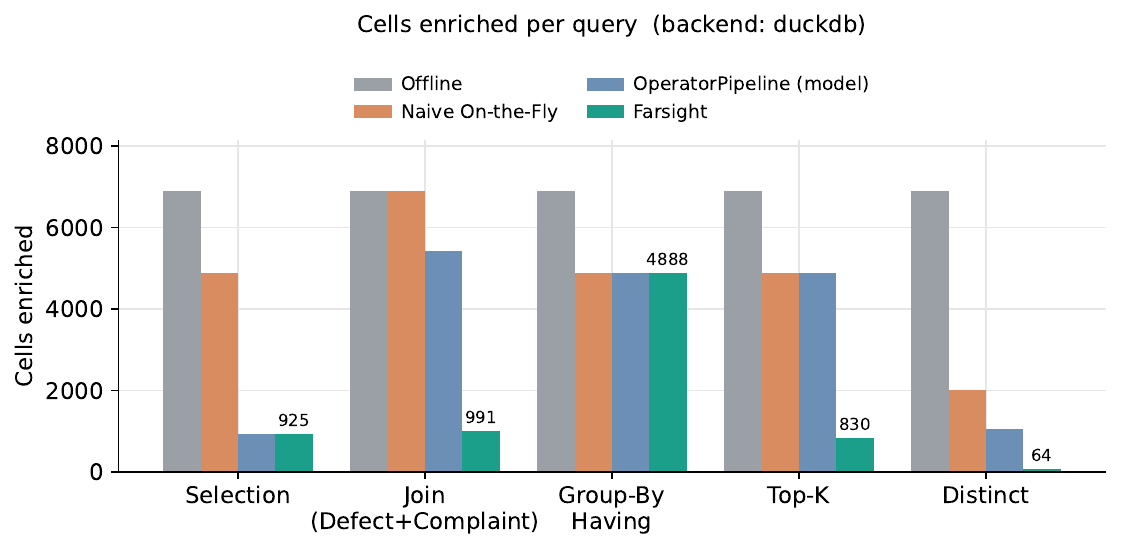}
\caption{Cells enriched per query. \system{} wins under join and deciding-value structure, and ties Naive on \texttt{GROUP BY}~/~\texttt{HAVING}, where a deciding value rarely exists.}
\label{fig:exp-enrichment}
\end{figure}

To isolate where each mechanism helps, we return to the synthetic workload, which lets us vary structure freely. Figure~\ref{fig:exp-enrichment} shows cells enriched per query. \system{} cuts cells sharply where the query carries structure to exploit.

\begin{itemize}
  \item \emph{Selection}: 925 calls against 4895 for Naive. The real predicate is pushed under the enrichment, so \texttt{NEGATIVITY} is computed only for rows that survive it.
  \item \emph{Join}: 991 against 6895. Join closure drops reviews and products that cannot join, and the closure carries each side's virtual predicate as a co-predicate guard, so a review whose product has already failed \texttt{DEFECT\_LEVEL = 'High'} is never enriched.
  \item \emph{Top-K}: 830 against 4895. The declared per-row bound, \texttt{NEGATIVITY} at most \texttt{LENGTH}/50, lets the threshold rule prune rows that cannot reach the top $k$.
  \item \emph{Distinct}: 64 against 2000. Once every distinct value is covered, no further cell can change the result.
\end{itemize}

One query does not benefit. On \texttt{GROUP BY}~/~\texttt{HAVING}, \system{} makes 4888 calls against 4895. The predicate \texttt{MAX(NEGATIVITY) > 0.95} is decided for a group only once a materialized value above 0.95 appears, and few groups have one, so the pruning rule rarely applies. The boundary is quantifiable: with deciding-value density $p = \Pr[\text{cell} > c]$ and $m$ cells per group, a group saves roughly its cells past the first deciding value, so the saving collapses as $p \cdot m$ falls below one; the sweep in Appendix~\ref{app:boundaries} lands this query's regime, $p \cdot m = 0.004$, at 0.2\%. The information that prunes is itself rare and must be bought. We report this plainly: deciding-value pruning is a property of the data's structure, not a uniform discount. OperatorPipeline gets the relation-local pushdown, so it matches \system{} on the bare selection, but it lacks join, deciding-value, and DISTINCT pruning, so \system{} beats it on the other four queries.

\subsection{Decomposition conformance and answer quality}
\label{app:conformance}

The conformance check of Section~\ref{sec:decomp} samples pairs, asks the served model (Qwen2.5-3B-Instruct, temperature 0) the binary predicate on each pair, and compares the answer with the decomposed form, two per-row extractions compared in SQL. Table~\ref{tab:conformance} reports it on the movie and BioDEX joins. On the movie joins the two forms disagree because the model answers ``not opposite'' on many pairs whose per-review labels are opposite; its per-review labels are 87.6\% accurate. On BioDEX the per-pair question has 3.6 times the recall of the per-paper extraction. With 500 pairs the standard error of a rate is about 0.022. The server's 4{,}096-token limit truncated 67 of the 150 BioDEX full texts to 3{,}600 tokens for both forms.

\begin{table}[t]
\centering
\caption{Conformance of the decomposed form with the per-pair predicate, and accuracy of each against gold labels, on 500 sampled pairs.}
\label{tab:conformance}
\footnotesize\setlength{\tabcolsep}{2.5pt}
\begin{tabular}{@{}lrrrr@{}}
\toprule
Join & Agree & Per-pair & Decomposed & Calls (pair / dec.) \\
\midrule
movie, one film & 54.6\% & 53.2\% & 70.2\% & 500 / 256 \\
movie, all films & 57.6\% & 63.0\% & 75.0\% & 500 / 2{,}000 \\
BioDEX (stratified) & 86.0\% & P 0.99, R 0.30 & P 0.95, R 0.084 & 500 / 150 \\
\bottomrule
\end{tabular}
\end{table}

Over the full BioDEX task (150 papers, 416 reaction labels), the forms score as follows against the gold reaction sets: the per-pair predicate, estimated from the 500-pair sample, precision 0.445, recall 0.300, F1 0.358 at 62{,}400 calls; LOTUS's \texttt{sem\_join} with $K = 20$, over abstracts, 0.386, 0.059, 0.103 at 3{,}000 calls; and the decomposition, 0.373, 0.080, 0.132 at 150 calls over full texts and 0.414, 0.073, 0.124 over abstracts. LOTUS's top-20 embedding prefilter alone, before any model call, has recall 0.335, which bounds its join. The decomposition is $20\times$ cheaper than LOTUS's join and more accurate; the per-pair predicate is the most accurate and $416\times$ more expensive. The analyst chooses between the two forms at declaration, informed by this check.

\subsection{Answer checks}
\label{app:checks}

Every harness compares \system's answer with a reference and records the result. Across the result files, 90 query runs record the check. Of these, 88 compare the answer with full enrichment (Offline) and 58 with the benchmark's gold SQL. The two runs without an Offline comparison are the SemBench e-commerce per-pair joins, Q8 and Q9, which are checked against the gold SQL. The 58 gold-SQL checks cover SemBench (wildlife 10, movie 11, medical 7, e-commerce 14), iPDB SemanticMovies (8), AirDialogue (3), and ABCD (5). The other 32 runs have no gold SQL to compare with: Amazon under the trained classifier (5) and under the served model (3), AG News (2), 20 Newsgroups (2), BioDEX at three sizes (3), and the synthetic workload with its sweeps (17). Their labels come from a trained classifier, the served model, or the synthetic generator, so full enrichment is their reference. Every run is checked at least once, 56 are checked both ways, and every check passes. An answer equal to its reference has no false-positive or false-negative tuple.

\section{Additional Experiments}
\label{app:experiments}

The body compares the systems and ablates the mechanisms; this appendix collects the boundaries and the remaining sweeps: mechanism limits, cross-query reuse, \texttt{DISTINCT} robustness, static-versus-dynamic per-instance counts, the warm-cache study, join-selectivity scaling, and budget allocation. They use the synthetic workload of Section~\ref{sec:exp-setup} unless noted, and cost is again the number of cells enriched.

\subsection{Warm-cache sweep}
\label{app:warmcache}

\begin{figure}[t]
\centering
\includegraphics[width=\linewidth]{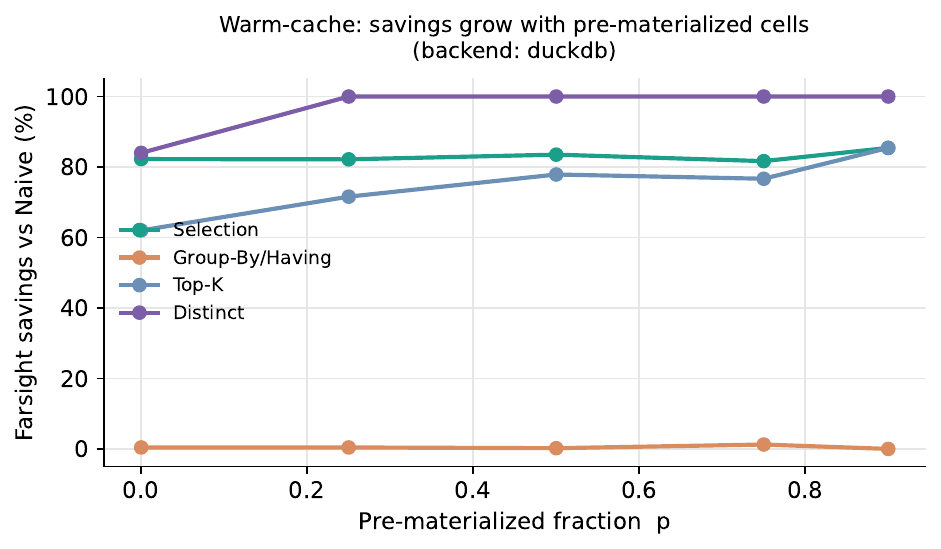}
\caption{\system{} savings against Naive as the pre-materialized fraction $p$ rises. \texttt{DISTINCT} saturates at $p = 0.25$, \texttt{TOP-K} climbs, selection is pushdown-driven and flat, and \texttt{GROUP BY}~/~\texttt{HAVING} stays near zero.}
\label{fig:exp-warmcache}
\end{figure}

The pruning checks need materialized values to prune, so their benefit grows as the database fills. We sweep the pre-materialized fraction $p$ and measure \system{} savings against Naive. Figure~\ref{fig:exp-warmcache} reports the result. \texttt{DISTINCT} reaches 100\% savings by $p = 0.25$: once a quarter of the cells are present, every distinct value is already covered and no further enrichment is needed. \texttt{TOP-K} climbs from 62\% at $p = 0$ to 85\% at $p = 0.9$ as more present cells raise the threshold. Selection holds near 82\% across the sweep, because its saving comes from real-predicate pushdown rather than the cache. \texttt{GROUP BY}~/~\texttt{HAVING} stays near zero throughout, for the reason given in the body: the \texttt{MAX(NEGATIVITY) > 0.95} deciding value rarely exists. The machinery pays off in the regime the paper targets, and we mark where it does not.

\begin{table}[htbp]
\centering
\caption{Cells enriched under static one-shot probing and dynamic re-probing, with the Offline ground-truth count. The designed \texttt{HAVING} instance places high values early so a deciding value settles each group.}
\label{tab:static-dynamic}
\begin{tabular}{llrrr}
\toprule
Query & $p$ & Offline & Static & Dynamic \\
\midrule
\texttt{HAVING}          & 0.0 & 1358 & 958 & 954 \\
\texttt{HAVING}          & 0.5 &  679 & 478 & 477 \\
\texttt{TOP-K}           & 0.0 & 1358 & 958 & 339 \\
\texttt{TOP-K}           & 0.5 &  679 & 114 &  97 \\
Designed \texttt{HAVING} & 0.0 &  240 & 240 & 134 \\
\bottomrule
\end{tabular}
\end{table}

\subsection{Mechanism boundaries}
\label{app:boundaries}
\label{sec:exp-reduction}
\label{sec:exp-static-dynamic}

The saving \system{} delivers has a quantifiable limit: a projected column needs every surviving cell by necessity. A HAVING whose groups are rarely decided early follows $p \cdot m$ (deciding-value density times group size): sweeping both knobs, the saving collapses smoothly from 43\% at $p \cdot m = 1.4$ to 17\% at $0.5$, under 5\% at $0.1$, and 0.2\% at $0.004$, the regime of the synthetic HAVING row. Wall-clock has a breakeven too: probing pays time to avoid calls, so \system{} wins iff the per-call cost exceeds its own time (probe, fetch, write-back) over the calls it saves. Over the 47 queries of Appendix~\ref{app:owncost} that ratio is 0.074\,ms per call saved; every enrichment function in this paper costs 0.56\,ms to 1.04\,s per call, far above it.

Dynamic re-probing never enriches more than a one-shot static probe, and enriches less when an early value prunes other cells (Figure~\ref{fig:exp-static-dynamic}; per-instance counts in Section~\ref{app:static-dynamic}). \system's own cost is measured in Appendix~\ref{app:owncost}.

\subsection{Cross-query reuse}
\label{app:reuse}

Materialization is a cross-query effect, so we run every in-fragment query of a benchmark in sequence on one engine, in the benchmark's order and in reverse, and compare with the sum of the same queries run cold (DuckDB, default allocator, $B = 64$). On the five synthetic queries, forward, the selection materializes 925 \texttt{NEGATIVITY} cells, after which the defect-and-complaint join pays 874 cells instead of 991, the \texttt{HAVING} query 3{,}577 instead of 4{,}888, and the \texttt{TOP-K} and \texttt{DISTINCT} queries nothing: 5{,}376 cells against 7{,}698 cold, 30.2\% fewer. In reverse, \texttt{DISTINCT} and \texttt{TOP-K} pay their cold costs and \texttt{HAVING} 4{,}053, after which the join pays 25 cells and the selection 2: the stored cells act as materialized values that let the probes prune, 4{,}974 cells in all, 35.4\% fewer. On the eleven distinct SemBench e-commerce queries the saving is 25.0\% forward and 19.8\% in reverse (65{,}338 cells cold for all twelve, of which Q5 and Q6 are the same query); on the five distinct iPDB queries, which mostly read different cells, it is 2.7\% and 1.4\%. Every answer in every sequence equals Offline's.

\subsection{DISTINCT saturation: seeds and skew}
\label{app:distinct-robust}

The \texttt{DISTINCT} counts of Table~\ref{tab:results} are batch-granular: saturation is detected after a full batch of $B = 64$ enrichments, so counts are multiples of 64. Across seeds 0--9 the count is 64 on every run, for the synthetic query and for AG News; the class distributions are near-uniform, so the first batch witnesses every declared value. Skew changes this. Reassigning the synthetic domain to 90\% / 9.5\% / 0.5\% (the rarest class covering 7 of the 1{,}049 surviving rows) yields per-seed counts from 64 to 256, median 96, over the same ten seeds: pruning cannot fire until the rarest class is sampled, the coupon-collector effect. The answer is exact on every seed, and the worst case stays below the operator pipeline's 1{,}049 and Naive's 2{,}000. ABCD's subflow attribute shows the same effect at full scale: its 96 values include rare ones, and over seeds 0 to 4 the \texttt{DISTINCT} query costs 1{,}024 to 6{,}528 cells (1{,}408 at the harness seed, Table~\ref{tab:results}), against 10{,}042 for Naive.

\subsection{Static versus dynamic, full counts}
\label{app:static-dynamic}

\begin{figure}[t]
\centering
\includegraphics[width=\linewidth]{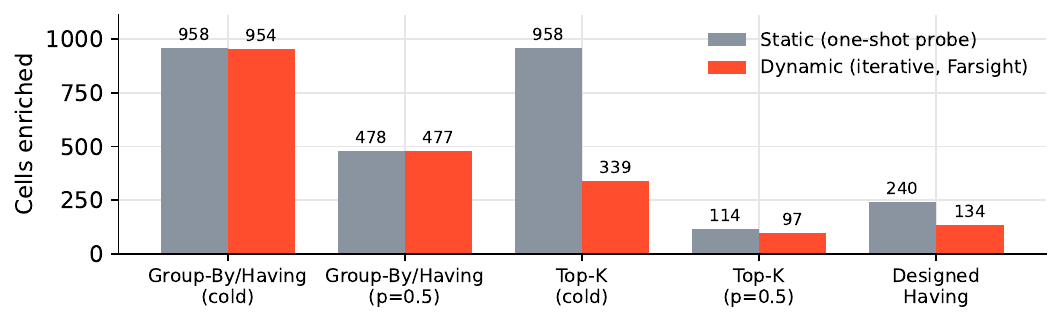}
\caption{Static versus dynamic probing, both lossless; dynamic never enriches more.}
\label{fig:exp-static-dynamic}
\end{figure}

Figure~\ref{fig:exp-static-dynamic} compares one-shot static probing with the dynamic re-probing of the loop, and Table~\ref{tab:static-dynamic} gives the per-instance counts, including two warm-start rows at $p = 0.5$. Every static and dynamic run matches the Offline answer, and dynamic is never worse than static. The gain tracks how much pruning an early value carries: large on \texttt{TOP-K} and the designed \texttt{HAVING} instance, marginal on the synthetic \texttt{HAVING} workload where groups hold few reviews.

\subsection{Join-selectivity scaling}
\label{app:scaling}

\begin{figure}[t]
\centering
\includegraphics[width=\linewidth]{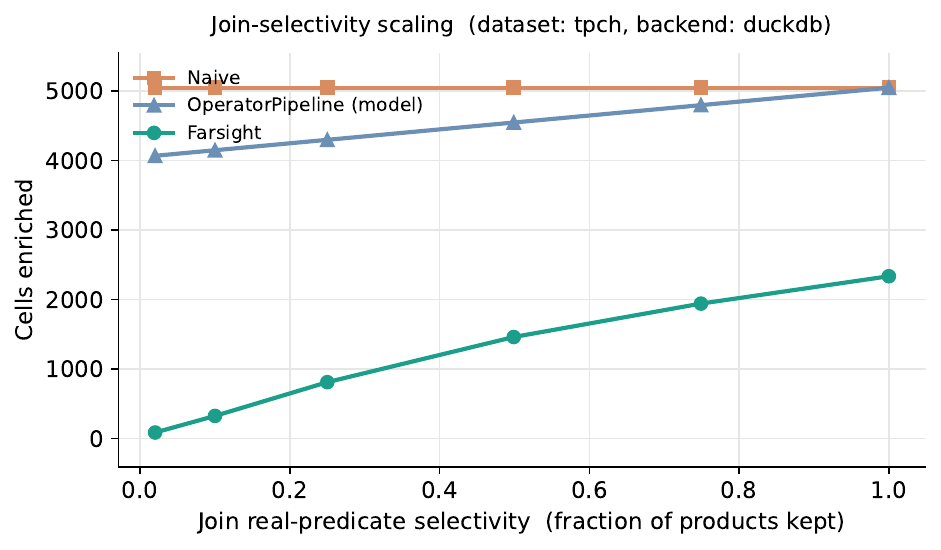}
\caption{Cells enriched on the join over 1{,}000 TPC-H orders as the real predicate tightens. \system's saving against Naive rises from 53.8\% to 98.3\% as the predicate keeps fewer products.}
\label{fig:exp-scaling}
\end{figure}

We run the join study on 1{,}000 TPC-H orders through DuckDB and vary a real predicate on the products side from keeping every row to keeping two percent. Figure~\ref{fig:exp-scaling} plots the cells each strategy enriches. Even when the predicate keeps every row, the cross-relation co-predicate guard already saves 53.8\%: a product materialized as failing \texttt{DEFECT\_LEVEL = 'High'} releases its reviews from enrichment. As the predicate tightens, join closure adds its structural pruning on top: savings reach 61.6\% at selectivity 0.75, 71.1\% at 0.50, 84.0\% at 0.25, 93.6\% at 0.10, and 98.3\% when the predicate keeps two percent of products (rate-rank allocation; under proportional allocation the same sweep saves 34.4\% to 97.7\%). The more the structure prunes, the more enrichment \system{} avoids.

\subsection{Budget allocation}
\label{app:allocation}

\begin{figure}[t]
\centering
\includegraphics[width=\linewidth]{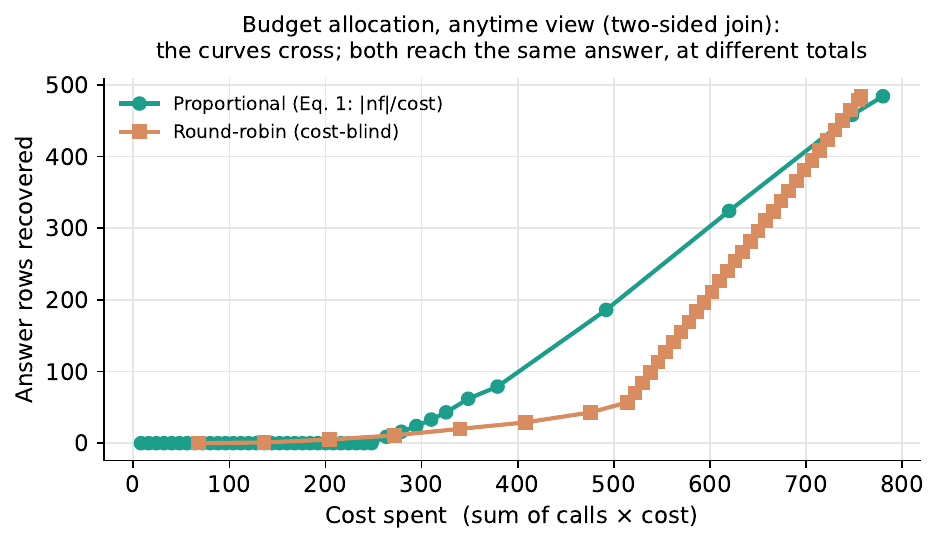}
\caption{Anytime answer rows against total cost for proportional and round-robin allocation on the two-sided join. Both reach the same exact answer; round-robin ends at a lower total here (614 calls against 660), and the curves cross along the way.}
\label{fig:exp-allocation}
\end{figure}

Each iteration of Algorithm~\ref{alg:farsight} splits a batch across the virtual attributes by one of the three rules of Algorithm~\ref{alg:allocate}. On the synthetic two-sided join of \texttt{CHEAP} and \texttt{PRICEY} attributes, all rules reach the same exact answer at different totals. In the run behind Figure~\ref{fig:exp-allocation}, proportional allocation pays 660 calls (total cost 780) and round-robin 614 (cost 757); a later run of all four rules gave 660 for proportional, 615 for round-robin, 611 for rate rank, and 610 for selective-first in either tie order. Figure~\ref{fig:exp-allocation} shows the anytime curves of proportional allocation and round-robin. They cross: proportional allocation drains the cheap, high-yield cells first and trails early while it pays for them, then pulls ahead once they start producing rows. Allocation is therefore a scheduling choice: it always changes the anytime curve, and under coupling it moves the total too. Table~\ref{tab:alloc} of the paper gives the queries of our benchmarks in which two or more attributes share a probe. On the seven other multi-attribute queries, wildlife Q5 to Q9, medical Q6, and this join, the allocators land on the same total, except for the 50-cell spread on this join.

Table~\ref{tab:alloc-seeds} repeats the allocation table of the paper over seeds 0 to 4. Selective-first does not move with the seed; rate rank and proportional allocation do, through which cells each batch samples.

\begin{table}[t]
\centering
\caption{Cells per allocator on the coupled queries: the harness-seed value printed in Table~\ref{tab:alloc}, then the median and the range over seeds 0 to 4.}
\label{tab:alloc-seeds}
\footnotesize\setlength{\tabcolsep}{2pt}
\begin{tabular}{@{}lrr@{}}
\toprule
Query & Proportional & Rate rank \\
\midrule
Synthetic join & 1{,}210; 1{,}223 [1{,}208--1{,}238] & 991; 982 [979--992] \\
Amazon complaint $\wedge$ rating & 3{,}117; 3{,}117 [3{,}110--3{,}131] & 3{,}005; 3{,}007 [3{,}003--3{,}013] \\
SemBench medical Q5 & 4{,}339; 4{,}320 [4{,}306--4{,}346] & 3{,}432; 3{,}430 [3{,}425--3{,}433] \\
ABCD two-conjunct & 2{,}858; 2{,}836 [2{,}826--2{,}850] & 2{,}653; 2{,}649 [2{,}647--2{,}649] \\
iPDB conjunctive join & 50{,}213; 49{,}235 [48{,}388--50{,}231] & 3{,}305; 3{,}305 [3{,}305--3{,}305] \\
e-commerce Q1 & 4{,}139; 4{,}152 [4{,}143--4{,}160] & 4{,}068; 4{,}054 [4{,}040--4{,}067] \\
e-commerce Q2 & 4{,}246; 4{,}270 [4{,}258--4{,}276] & 4{,}138; 4{,}119 [4{,}113--4{,}164] \\
e-commerce Q5 (= Q6) & 6{,}924; 6{,}945 [6{,}910--6{,}968] & 5{,}957; 5{,}954 [5{,}952--5{,}958] \\
e-commerce Q7 & 2{,}900; 2{,}900 [2{,}900--2{,}900] & 2{,}900; 2{,}900 [2{,}900--2{,}900] \\
e-commerce Q10 & 12{,}167; 12{,}140 [12{,}085--12{,}209] & 8{,}231; 8{,}236 [8{,}233--8{,}553] \\
e-commerce Q11 & 24{,}440; 24{,}593 [24{,}571--24{,}647] & 16{,}406; 16{,}706 [16{,}550--17{,}310] \\
e-commerce Q12 & 6{,}195; 6{,}207 [6{,}176--6{,}240] & 4{,}425; 4{,}425 [4{,}424--4{,}426] \\
e-commerce Q13 & 6{,}086; 5{,}979 [5{,}953--6{,}053] & 4{,}787; 4{,}694 [4{,}320--4{,}859] \\
e-commerce Q14 & 70; 67 [65--68] & 70; 67 [65--68] \\
\bottomrule
\end{tabular}
\end{table}

\subsection{Farsight's own cost}
\label{app:owncost}

Section~\ref{sec:exp-overhead} summarizes these measurements. They cover the 47 queries that run against a deterministic oracle (the SemBench, iPDB, AirDialogue, ABCD, and synthetic queries, three out-of-fragment wildlife queries included), each run once at the paper's batch sizes in the default configuration on DuckDB, every answer asserted equal to Offline; the one-minute load average stayed between 1.1 and 3.6. Over the 47 queries, \system{} enriches 137{,}952 cells, against 1{,}804{,}712 under Naive and 2{,}148{,}414 under full enrichment, and spends 40.5\,s in probes, 66.8\,s fetching rows, 16.9\,s writing back, and 0.2\,s in final queries. Its own time is 0.074\,ms per call saved against Naive. The probe per iteration costs 1 to 117\,ms; the most expensive is the AirDialogue \texttt{HAVING} probe, whose correlated subquery scans 361{,}822 rows.

Write-back is one \texttt{UPDATE} per attribute per batch. With one \texttt{UPDATE} per cell instead, the same cells and answers take 0.73\,s against 0.11\,s on the synthetic join, 3.64\,s against 0.58\,s on e-commerce Q13, and 4.55\,s against 1.00\,s on AirDialogue \texttt{HAVING}.

Table~\ref{tab:bsweep} varies the batch size. A larger batch runs fewer probes and usually enriches more cells, since each batch is drawn from a probe that does not yet reflect the batch's own values. The count is not monotone in $B$, because $B$ also changes which cells the seeded sample draws: e-commerce Q13 pays 4{,}372 cells at $B = 16$, 4{,}787 at 64, and 4{,}585 at 256.

\begin{table}[t]
\centering
\caption{Batch size against cells, iterations, and probe seconds. The $B = 64$ row is a separate run from Table~\ref{tab:overhead}.}
\label{tab:bsweep}
\footnotesize\setlength{\tabcolsep}{2pt}
\begin{tabular}{@{}rlll@{}}
\toprule
$B$ & e-commerce Q13 & AirDialogue \texttt{HAVING} & synthetic join \\
\midrule
16 & 4{,}372 / 278 / 12.1 & 4{,}640 / 291 / 35.0 & 973 / 63 / 0.45 \\
64 & 4{,}787 / 81 / 3.4 & 4{,}928 / 78 / 9.4 & 991 / 17 / 0.14 \\
256 & 4{,}585 / 25 / 1.1 & 5{,}120 / 21 / 2.3 & 1{,}045 / 6 / 0.05 \\
1{,}024 & 4{,}594 / 13 / 0.5 & 6{,}144 / 7 / 0.7 & 1{,}301 / 4 / 0.04 \\
\bottomrule
\end{tabular}
\end{table}

Sampling is reproducible because each probe result is sorted by key before the seeded sample is drawn. Without the sort, a probe with no \texttt{ORDER BY} returns keys in scan order, which varies between runs on tables DuckDB scans in parallel: the submitted prototype's AirDialogue \texttt{HAVING} count varied from 4{,}672 to 4{,}928 over five repeats at one seed, every run exact. With the sort, a seed reproduces a run, and different seeds still give different counts (Appendix~\ref{app:allocation}).

\subsection{Data-size sweep}
\label{app:tpch}

Section~\ref{sec:exp-when} summarizes this sweep. TPC-H's generator (DuckDB \texttt{dbgen}) supplies the synthetic schema at scale factors 0.01 to 1.0, orders mapped to \texttt{PRODUCTS} and line items to \texttt{REVIEWS}; the paper's original setting, the first 1{,}000 orders at scale 0.01 (5{,}048 virtual cells), is the smallest size of every row. Table~\ref{tab:tpch} gives the smallest and largest size each query completed within the time budget; the \texttt{HAVING} query did not finish at scale 0.03 and above, and nothing is extrapolated. The sweep ran on SQLite, the harness's second engine, and on DuckDB for \texttt{HAVING}; at the smallest size all six queries return identical cell counts and answers on both engines. Every \system{} answer equals Offline's.

\begin{table}[t]
\centering
\caption{\system's cells as the data grows. Size: virtual cells in both relations; fraction: \system{} cells over Naive cells.}
\label{tab:tpch}
\footnotesize\setlength{\tabcolsep}{2.5pt}
\begin{tabular}{@{}lrrrrr@{}}
\toprule
 & \multicolumn{2}{c}{smallest} & \multicolumn{2}{c}{largest} & growth \\
Query & cells & fraction & size / cells & fraction & data / cells \\
\midrule
selection & 778 & 0.19 & 750{,}572 / 120{,}541 & 0.20 & 149 / 155$\times$ \\
join, selectivity 0.25 & 804 & 0.16 & 225{,}566 / 34{,}097 & 0.15 & 45 / 42$\times$ \\
join, selectivity 0.98 & 2{,}304 & 0.46 & 225{,}566 / 103{,}770 & 0.46 & 45 / 45$\times$ \\
\texttt{HAVING} (rare value) & 4{,}039 & 1.00 & 75{,}175 / 59{,}955 & 1.00 & 15 / 15$\times$ \\
\texttt{TOP-K} & 755 & 0.19 & 2{,}250{,}093 / 37{,}848 & 0.021 & 446 / 50$\times$ \\
\texttt{DISTINCT} & 64 & 0.064 & 7{,}501{,}215 / 64 & 0.00004 & 1{,}486 / 1$\times$ \\
\bottomrule
\end{tabular}
\end{table}

\subsection{Declaration, staleness, and domains}
\label{app:declare}

\emph{Declaration.} \texttt{declare\_attribute} issues \texttt{ALTER TABLE ADD COLUMN} for the value column and for its flag column (\texttt{SMALLINT DEFAULT 0}) and registers the function. In a session that first runs the synthetic selection (925 cells), declaring \texttt{DEFECT\_LEVEL} takes 1.3\,ms, and the join that follows enriches 874 cells in 16 iterations. On a 20{,}000-dialogue slice of AirDialogue, a \texttt{HAVING} query (4{,}864 cells), the declaration of \texttt{STATUS} (1.1\,ms; 4.5\,ms on all 361{,}822 rows), and a \texttt{DISTINCT} over \texttt{STATUS} (896 cells in 15 iterations, against 40{,}000 under full enrichment) run in sequence. In both sessions the cells of the earlier attribute survive the declaration, and the second query costs exactly what it costs when the schema declares the attribute in advance.

\emph{Invalidation.} Table~\ref{tab:invalidation} updates base rows of the synthetic join, invalidates the cells that read them, and reruns the join; without invalidation the rerun computes nothing and returns a stale answer. Revising \texttt{NEGATIVITY}'s function under a version tag resets its column automatically (3.4\,ms); the join then costs 437 cells, 44\% of its cold 991, the same as a manual \texttt{invalidate\_attribute}, and without version strings the rerun returns the old function's answer.

\begin{table}[t]
\centering
\caption{Invalidation after base-row updates on the synthetic join (991 cells cold).}
\label{tab:invalidation}
\footnotesize\setlength{\tabcolsep}{3pt}
\begin{tabular}{@{}rrrr@{}}
\toprule
Rows updated & Cells reset & Rerun cells & Stale answer without reset \\
\midrule
1\% & 4 of 49 & 3 & correct \\
5\% & 20 of 245 & 18 & wrong by 2 rows \\
20\% & 68 of 979 & 65 & wrong by 5 rows \\
\bottomrule
\end{tabular}
\end{table}

\emph{Mis-declared domains.} On the synthetic and AG News \texttt{DISTINCT} queries over seeds 0 to 9, a domain that omits a common value raised the domain error on all 70 runs, after 1 to 25 cells; after widening, the reruns cost a median of 65 to 68.5 cells against 64 with the right domain. A domain that omits a value present on about 0.5\% of rows returned an answer without it on 33 of 50 runs. Table~\ref{tab:audit} gives the share of those silent runs that the audit of $k$ still-missing cells detects on its first draw.

\begin{table}[t]
\centering
\caption{Silent runs under a rare omitted value, and the share the audit detects.}
\label{tab:audit}
\footnotesize\setlength{\tabcolsep}{3pt}
\begin{tabular}{@{}lrrrr@{}}
\toprule
Setting & Silent & $k = 16$ & $k = 64$ & $k = 256$ \\
\midrule
synthetic & 5 of 10 & 0\% & 40\% & 80\% \\
AG News, World & 8 of 10 & 25\% & 38\% & 88\% \\
AG News, Sports & 8 of 10 & 0\% & 25\% & 88\% \\
AG News, Business & 5 of 10 & 20\% & 40\% & 80\% \\
AG News, Sci/Tech & 7 of 10 & 0\% & 0\% & 86\% \\
\bottomrule
\end{tabular}
\end{table}

\section{Extended Related Work}
\label{app:relwork}

\paragraph{Semantic operators and declarative AI analytics.}
Several recent systems expose LLM-backed computation through a new operator algebra. LOTUS~\cite{patel2024lotus} offers dataframe operators \texttt{sem\_filter}, \texttt{sem\_map}, \texttt{sem\_join}, \texttt{sem\_topk}, and \texttt{sem\_agg}, with cost reduction via proxy-model cascades carrying probabilistic precision and recall guarantees against a ``gold'' reference algorithm. Palimpzest~\cite{liu2025palimpzest} optimizes plans over model choice, hardware, prompts, and inference strategy under a cost, runtime, and quality tradeoff. DocETL~\cite{shankar2024docetl} agentically rewrites document pipelines of map, reduce, resolve, and filter operators. SUQL~\cite{liu2024suql} adds \texttt{SUMMARY} and \texttt{ANSWER} primitives to SQL over free text. \system{} extends the schema instead: the analyst writes plain SQL, the optimizer derives enrichment necessity from relational structure, and the answer is lossless with respect to full enumeration over the declared attributes on the conjunctive monotone fragment (Theorem~\ref{thm:lossless}), not a proxy or quality budget.

\paragraph{LLM predicates inside the SQL engine.}
iPDB~\cite{kumarasinghe2026ipdb} extends DuckDB with a relational \texttt{predict} operator, new SQL syntax (\texttt{CREATE MODEL}, \texttt{LLM}, \texttt{PREDICT}), and in-executor optimizations: prompt deduplication, multi-row marshaling, rate-limit-compliant parallelism, semantic predicate ordering, and a planning-time LLM-driven decomposition of binary predicates into unary feature extractions plus relational joins. That decomposition is approximate; \system's (Section~\ref{sec:binary}) is reviewed, checked on a sample, and accepted once at declaration, persists as normal schema, and the probe runtime over it is lossless. iPDB is a DuckDB extension, while \system{} is engine-agnostic middleware.

\paragraph{Approximate query processing over multimodal data.}
ThalamusDB~\cite{jo2024thalamusdb} processes SQL with natural-language predicates over multimodal data, returning deterministic error bounds via interval answers and prioritized subset processing. Broader approximate-QP work (BlinkDB-style sampling~\cite{agarwal2013blinkdb}, online aggregation~\cite{hellerstein1997online}) trades exactness for latency. \system{} is complementary: it prunes structurally and remains lossless.

\paragraph{Lazy enrichment and on-demand data cleaning.}
EnrichDB, set out as a vision~\cite{ghosh2022enrichmentcase} and built into the query-time engine JENNER~\cite{ghosh2022jenner}, treats a model-computed value as enrichment that lives in the schema and is invoked from SQL at query time, rather than as a new operator language. Where EnrichDB orders enrichments with a cost-based planner, \system{} derives for each attribute a plain-SQL query returning exactly the cells a query depends on, not a cost estimate.

Deferred enrichment, especially for data cleaning, has a longer lineage. ImputeDB~\cite{cambronero2017imputedb} integrates imputation into query plans at query time; this is essentially \system's naive strategy, where every dependent cell is enriched by a call. ActiveClean~\cite{krishnan2016activeclean} and BoostClean~\cite{krishnan2017boostclean} instead drive cleaning by downstream ML-model accuracy. All these share the structural question \emph{which cells must be enriched to settle the query result}; what differs is the enrichment unit (impute vs.\ LM call), correctness target, and deployment surface.

ZIP~\cite{lin2024zip} (and its predecessor QUIP~\cite{lin2022quip}) preserves missing rows via outer-join encoding and defers imputation through the pipeline, cutting statistical-imputation cost by an order of magnitude. \system{} shares this lazy-enrichment idea but differs on three axes: it is middleware rather than an engine modification; its probe queries extend beyond SPJ to GROUP BY / HAVING, TOP-K, and DISTINCT (Section~\ref{sec:nf-leaf}), which ZIP leaves to future work; and it treats the enrichment output as the cell's committed value, lossless by construction (Theorem~\ref{thm:lossless}), not an estimate under a fixed imputation model.

\paragraph{Semi-join reduction and classical query optimization.}
\system's probe-query synthesis adapts classical query-optimization primitives. The \texttt{GROUP BY}~/~\texttt{HAVING} settlement tests (Section~\ref{sec:nf-leaf}) adapt the aggregate pushdown of Yan and Larson~\cite{yan1994eager} and Chaudhuri and Shim~\cite{chaudhuri1996aggregate}; \texttt{TOP-K} thresholding adapts Fagin's threshold-algorithm family~\cite{fagin1996threshold,fagin1999combining} to domain-bound reasoning rather than sorted attribute access. The join closure (Section~\ref{sec:nf-closure}) adapts Yannakakis-style semi-join reduction~\cite{yannakakis1981algorithms} via the necessity-filter principle; the outer-join extension left as future work (Section~\ref{sec:conclusion}) would start from Galindo-Legaria~\cite{galindo1997outerjoins} and Rao et~al.~\cite{rao2004outerjoin}. Ordering expensive predicates under a cost model goes back to predicate migration~\cite{hellerstein1993predicate}, and MauveDB~\cite{deshpande2006mauvedb} exposed model outputs as relational views, kept eagerly consistent rather than filled on demand. The settled and necessary definitions of Section~\ref{sec:correctness} are the certain-answer notion over incomplete databases~\cite{imielinski1984incomplete,libkin2016sql}; the necessity filter is that test made executable, per attribute, as a probe the host engine runs. These techniques never encounter one obstacle: a virtual cell can be \emph{missing} rather than absent, and missing cells can mutually block each other across a join, since one cell's necessity depends on a partner that is itself uncomputed. \system{} resolves this with the iterative loop, re-running probe queries as cells become known.

\section{Proofs}
\label{app:proof}\label{app:termination}

This appendix proves Theorem~\ref{thm:lossless} and Proposition~\ref{prop:termination}. We first define in full the two notions the theorem uses, the fragment and slack.

\paragraph{The fragment.} A query is in the \emph{conjunctive monotone fragment} of SQL when it uses only selection (real and virtual predicates), projection, inner joins, GROUP BY with HAVING over \texttt{MAX}, \texttt{MIN}, or \texttt{SUM}, ORDER BY with LIMIT and ties broken by primary key, and DISTINCT. Each settlement test fires only under its conditions in Table~\ref{tab:settlement}: a bounded domain, or for TOP-K a declared per-row bound; real group keys and a keys-only \texttt{SELECT} list for HAVING, and for \texttt{SUM} a non-negative domain and no join that multiplies the aggregate relation's rows; a non-nullable attribute for DISTINCT; and a survival population the closure can decide (no blocked edge, no edge keyed on $A_i$, no cycle). Where a condition fails, the test admits every cell. An enrichment function is honest when every value it returns lies in its declared domain and, for \texttt{TOP-K}, under its declared per-row bound. $\widehat{Q}$ is the final query of Section~\ref{sec:soundness}, and $D^*_f$ is the completion of Section~\ref{sec:notation}: every computed cell keeps its stored value, and every cell still missing after the run is filled by its enrichment function. In Theorem~\ref{thm:soundness} the run is the enrichment of $S$, so $D^*_f$ is a completion of $D'$.

\paragraph{Slack.} Let $S = \bigcup_i \nf_Q(A_i)[D]$ be the cells the probes return on a state $D$, let $c = t[A_i]$ be a cell of $S$, and write $d_{\min}$ and $d_{\max}$ for the least and greatest values of $\mathrm{dom}(A_i)$. The cell $c$ is \emph{not slack} when the following four conditions hold.
\par\noindent (1)~\emph{One path.} $A_i$ occurs once in $Q$, in one of five positions: a selection predicate $p$, or the \texttt{SELECT} list, of a query with no grouping, \texttt{DISTINCT}, or \texttt{LIMIT}; the aggregate of \texttt{HAVING MAX}, \texttt{MIN}, or \texttt{SUM}, where the row of $t$ joins into tuples of a single group; the only column of \texttt{SELECT DISTINCT}; or the key of \texttt{ORDER BY $A_i$ DESC LIMIT $k$}, whose \texttt{SELECT} list includes the key of $t$'s relation.
\par\noindent (2)~\emph{A test applies.} The position's validity conditions in Table~\ref{tab:settlement} hold.
\par\noindent (3)~\emph{Known population.} The join graph of $Q$ is connected and acyclic, and every join condition reads only real columns. In the last three positions, every cell of another virtual attribute that $Q$ reads is materialized.
\par\noindent (4)~\emph{Open domain.} For every virtual attribute other than $A_i$ and every row, some value of its domain passes all of $Q$'s predicates on it. For $A_i$, in the selection position some value of $\mathrm{dom}(A_i)$ passes $p$ on $t$ and another fails it. In the projection and \texttt{DISTINCT} positions, $\mathrm{dom}(A_i)$ has at least two values. Under \texttt{HAVING}, the group of $t$ fails when each of its missing members takes $d_{\min}$ (for \texttt{MIN}, $d_{\max}$). Under \texttt{TOP-K}, $\tau_k$ is defined, $\tau_k > d_{\min}$, and some value $v$ of $\mathrm{dom}(A_i)$ satisfies $\tau_k < v \le b(t)$.

Each condition is decided by $Q$, the declarations, and the materialized cells, without calling a model. A cell of $S$ is \emph{slack} when one of them fails. Section~\ref{sec:soundness} groups the failures into four situations, one per condition. Each condition is needed. For each one, the probe can return a cell that violates only that condition and is not necessary. For (1), \texttt{SELECT DISTINCT B} with a predicate on $A_i$ returns the cell of a row whose value of \texttt{B} another surviving row already outputs. For (2), over a domain with negative values the \texttt{SUM} tests are off, so the probe returns the cells of a group that fails whatever they hold. For (3), when a join condition reads a virtual attribute of the other relation, the probe does not inspect that relation, so it returns cells even when every row there fails a real predicate and the answer is empty. For (4), a selection predicate that every value of $\mathrm{dom}(A_i)$ passes leaves the answer the same whatever $c$ holds, and so does a \texttt{HAVING SUM} group that passes even with its missing members at $d_{\min}$.

\begingroup\renewcommand{\thetheorem}{3.1}\renewcommand{\theHtheorem}{restated.3.1}
\begin{theorem}[Losslessness and minimality, restated]
\label{thm:soundness}\label{cor:necessity}
Let $Q$ be in the conjunctive monotone fragment, let every enrichment function be honest, and let $D$ be any partially materialized state. Let $S = \bigcup_i \nf_Q(A_i)[D]$ be the cells the probes return and $D'$ the state after enriching exactly $S$. Then
\begin{itemize}
    \item[\textbf{(a)}] $\widehat{Q}[D'] = Q[D^*_f]$ under the deterministic tie order.
    \item[\textbf{(b)}] Every cell in $S$ that is not slack is necessary for $Q$ on $D$ (Definition~\ref{def:necessary}).
\end{itemize}
\end{theorem}\endgroup

We prove (a) and (b) separately.

\subsection{Proof of (a): losslessness}
\label{app:proof-a}

\emph{Remark.} Acyclicity is used only by the settlement side: on a cyclic join graph every probe condition remains sound (the closure fixpoint applies per-edge tests that are sound individually, see the join case below), so cycles cost savings, not correctness (Section~\ref{sec:nf-closure}).

\begin{proof}[Proof of (a)]
By structural induction on the operator tree of $Q$. Since each cell's value is cached on first computation and reused, every cell in $S$ holds in $D'$ exactly the value it holds in $D^*_f$, and $D'$ differs from $D^*_f$ only on cells outside $S$, which remain missing. $D^*_f$ fills the cells that $D'$ leaves missing with whatever values the enrichment functions return there. The argument below never uses which values those are, only that the functions are honest, which is what makes (a) hold for non-deterministic functions. Note that $D'$ is \emph{not} a completion: the final query $\widehat{Q}$ (Section~\ref{sec:soundness}) evaluates over it with standard SQL semantics, where a missing cell's predicate is $\mathsf{UNKNOWN}$ and an aggregate skips it. Each operator case below therefore discharges two obligations per settlement test: no cell outside $S$ can change the operator's output under any completion (invariance), and the operator's standard evaluation over $D'$ equals its evaluation over $D^*_f$ (reproduction).

We carry one invariant up the tree. For each subexpression $Q'$, every $\NULL$ cell whose value can change $Q'[D^*_f]$, for any completion realizing the surrounding context, lies in $S$.

\emph{Base relation.} $Q' = R$. No operator has read $A_i$ yet, so no $\NULL$ cell affects the output of $Q'$ beyond carrying its own row. The invariant holds vacuously: a cell affects $Q'$ only if a parent operator reads it.

\emph{Selection $\sigma_p(Q')$.} If $p$ is a real predicate, it reads no virtual cell, and a row it drops is gone under both $D'$ and $D^*_f$; the cells of a dropped row cannot affect any output and need not be in $S$, matching the predicate-pruning step of Section~\ref{sec:nf-closure}. If $p$ is a virtual predicate on $A_i$, then under $D^*_f$ the row survives iff $p$ holds of $t[A_i]$, so the cell's value can change the output and the probe query admits it (it is $\NULL$, on a row not otherwise excluded), placing it in $S$. Either way every cell that can change $\sigma_p(Q')$ is in $S$.

\emph{Conjoined virtual predicates (co-predicate guards).} Suppose $p_j$ on $A_j$ also constrains $t$'s row, on the same relation or on a join partner, and $t[A_j]$ (resp.\ the partner's cell) is materialized and fails $p_j$. The cached value makes the failure permanent: the row is excluded from $Q[D^*]$ for \emph{every} completion $D^*$, so no cell on it can change the output, and the guard excludes it from $\nf_Q(A_i)$ soundly. If instead the sibling cell is $\NULL$ or passing, the guard admits the row, and the cell stays in $S$ whenever its own role requires it. The guards therefore never exclude a cell that some completion needs.

\emph{Projection $\pi_L(Q')$.} If $A_i \notin L$, projection only drops columns; a $\NULL$ cell of $A_i$ affects the output only through predicates or keys handled at other operators, so the invariant passes through unchanged. If $A_i \in L$, then $A_i$ is \emph{projected}: for every row $t$ that survives to this projection, $t[A_i]$ appears in an output tuple, so its value affects $Q'[D^*_f]$ directly. The probe query for $A_i$ admits every surviving $\NULL$ row (a projected occurrence has no settlement test, except the TOP-K threshold, whose excluded rows never reach the output at all, Section~\ref{sec:nf-leaf}; predicate pruning still applies, and a dropped row is dropped under every completion), so each such cell is in $S$. This is the case the settlement tests must not touch.

\emph{Inner join $Q_1 \bowtie_p Q_2$.} If $p$ reads only real columns, the edge is crossed (Section~\ref{sec:nf-closure}) and the semi-join keeps exactly the rows with a join partner that could still survive: the chain carries the partner's real predicates as written and its virtual predicates as co-predicate guards, so a row whose every partner is dangling or already failing is excluded, and by the co-predicate case that exclusion is sound. If $p$ reads a virtual attribute on the near side against a real column on the far side, the edge is crossed in guarded form: a row is excluded only when its key cell is materialized and no far-side partner passes, and the cached value makes that failure permanent under every completion, the same argument as the co-predicate case. On the acyclic join trees of the fragment the chain of these per-edge tests excludes only dangling rows~\cite{yannakakis1981algorithms}, which contribute nothing under any completion; on a cyclic graph the closure fixpoint of Algorithm~\ref{alg:rowsurvival} still applies each edge's test, which remains sound, and only the settlement populations are lost. If $p$ reads $A_i$ on the near side, the guarded form is true on every probed row and prunes nothing; if a real selection sits on the far side, filter lifting adds the sound prerequisite that some far-side row satisfies it, so when none does every cell is excluded (no completion can join), and otherwise all stay in $S$. If $p$ reads a virtual attribute on the far side, the far relation is blocked and admits everything, which is sound. By the inductive hypothesis the invariant holds for $Q_1$ and $Q_2$ separately, and the join reads no new virtual cell beyond $p$.

\emph{Settlement populations.} The three remaining operators settle outcomes through cells that already decide them, and each settlement test must measure the row population the final query reads. A row is \emph{definitely in} that population (the tuples that certainly survive, Section~\ref{sec:nf-generic}) when its real predicates hold, every virtual predicate on it is materialized and passing, and a materialized passing join-partner chain exists; it is \emph{possibly in} when every such condition is $\NULL$ or passing. Pruning decisions below use materialized values from definitely-in rows only and account for possibly-in rows by their extremes. Definiteness requires the closure chain to carry every join condition, which holds exactly when the join graph is a tree the closure covers; when an edge is blocked, keyed on $A_i$, or part of a cycle or parallel edge, the definitely-in set is undecidable and the settlement test admits every $\NULL$ row.

\emph{GROUP BY $K$ with HAVING $\mathit{agg}(A_i)\,\theta\,c$.} Grouping reads $K$; HAVING reads the aggregate of $A_i$. If $A_i$ is used only in the aggregate, the settlement test (Section~\ref{sec:nf-leaf}) excludes a $\NULL$ cell only when its group is decided, and both obligations transfer per aggregate. For \texttt{MAX}: decided true by a definitely-in materialized value above $c$, which the final partial \texttt{MAX} still contains; decided false when no cell filled to $\max(\mathrm{dom})$ exceeds $c$, and the final partial \texttt{MAX} is no larger (an all-missing group aggregates to $\NULL$, failing the HAVING, the same false outcome); duplication under a join changes no maximum. \texttt{MIN} symmetrically. For \texttt{SUM} under the theorem's hypotheses (non-negative domain; no join multiplies the aggregate relation's rows, a foreign-key join to a relation key preserving each row's single contribution): decided true requires the SQL sum of materialized members to exceed $c$, and since remaining fills are non-negative both the true sum and the final partial sum dominate it; decided false requires the fill-to-$d_{\max}$ bound to stay at or below $c$, and both the true sum and the final partial sum are dominated by it. Each outcome is therefore invariant over completions and reproduced over the pruned state. Undecided groups admit their $\NULL$ cells, which are in $S$. If $K$ contains any virtual attribute, $A_i$ or another, the rule is suppressed outright and every missing cell in scope stays admitted (Section~\ref{sec:nf-leaf}); if $A_i$ is projected in any form (the tested aggregate, another aggregate over the same column, or the bare column), the cell's exact value reaches the output and the projection case keeps its surviving cells in $S$.

\emph{ORDER BY $A_i$ DESC LIMIT $k$ with tie-break.} The final query orders by $(A_i\ \mathrm{DESC}, \mathit{pk})$, so the output is a deterministic function of the multiset of values. Let $\tau_k$ be the $k$-th value among definitely-in materialized rows. A $\NULL$ row whose declared bound is strictly below $\tau_k$ ranks below $k$ definitely-in rows under every completion and is excluded soundly. A $\NULL$ row whose bound reaches $\tau_k$, even by equality, could tie into the top $k$ under the tie-break, so the threshold test is non-strict and keeps it in $S$. Any row that reaches the output carries its $A_i$ value into the output, so its cell is retained; and the final query reads only materialized rows, which by the threshold rule excludes no row that any completion could place in the top $k$.

\emph{DISTINCT on $A_i$ (domain saturation).} The output is the set of $A_i$ values on surviving rows. Every materialized value on a definitely-in row is in the output under every completion, and every $\NULL$ cell takes some value of $\mathrm{dom}(A_i)$. Once the definitely-in materialized values cover all of $\mathrm{dom}(A_i)$, a completion can only repeat values already present, so no $\NULL$ cell changes the output and all are excluded soundly; the final query's materialized-only guard then drops exactly rows whose value is already covered, preserving the set. Below saturation every $\NULL$ row on a possibly-in row is admitted. If a $\NULL$ cell affects survival of its own row through predicates or joins, those operators handle it above.

Each operator reads only $K$, $p$, the aggregate, or the projection list, so the cases above are exhaustive for the fragment. By induction every $\NULL$ cell whose value can change $Q[D^*_f]$ lies in $S$, hence $\widehat{Q}[D'] = \widehat{Q}[D^*_f]$, and on the complete $D^*_f$ the guards are vacuous, so this is the fully enriched answer $Q[D^*_f]$ under the deterministic tie order.
\end{proof}

\subsection{Proof of (b): minimality}
\label{app:proof-b}

\begin{proof}[Proof of (b)]
Let $c = t[A_i]$ be a cell of $S$ that is not slack, so conditions (1) to (4) hold. By Definition~\ref{def:necessary}, it suffices to build two completions $D_1$ and $D_2$ of $D$ that differ only in the value of $c$ and give different answers. Both fill every other missing cell the same way, as chosen below, so any difference between the two answers comes from $c$.

We first show that $t$'s row reaches the outcome that reads $c$. The probe returned $c$, so its row satisfies $\mathit{LC}$ and $\mathit{JC}$. By (3), every join condition reads only real columns, so the closure of Section~\ref{sec:nf-closure} contains every relation of $Q$, and $\mathit{JC}$ finds a tuple $\rho$ of $Q$'s join that contains $t$'s row, satisfies every real predicate of $Q$, and fails no materialized virtual predicate. In both completions, fill each missing cell of another virtual attribute with a value that passes $Q$'s predicates on it, which exists by (4). Then $\rho$ satisfies every condition of $Q$ that does not read $A_i$. In the last three positions, (3) gives more. No virtual cell other than those of $A_i$ is missing, so whether a tuple satisfies the conditions of $Q$ that do not read $A_i$ is the same in every completion. The tuples that certainly survive are then exactly the tuples that reach the outcome, and each settlement test reads the same population as $Q$.

\emph{Selection.} Let $v_1$ pass $p$ on $t$ and $v_2$ fail it, by (4). With $c = v_1$, $\rho$ is in the answer. With $c = v_2$, no tuple containing $t$'s row is in it. Every other tuple is the same in both completions, so the two answers differ in the multiplicity of $\rho$'s output row.

\emph{Projection.} Set $c$ to two different values of $\mathrm{dom}(A_i)$, by (4). The tuple $\rho$ reaches both answers and outputs a different value of $A_i$ in each. Every other tuple is the same, so the two answers differ.

\emph{\texttt{HAVING MAX}.} By (1), $t$'s row falls in one group $G$. Write its \texttt{HAVING} test as $\mathit{agg}(A_i) > c_0$. Since the settled-in test did not remove $c$, no materialized member of $G$ exceeds $c_0$. Since $\mathit{GC}$ kept $c$, $G$ passes with its missing members at $d_{\max}$, so $d_{\max} > c_0$. By (4), $G$ fails with its missing members at $d_{\min}$, so $d_{\min} \le c_0$. Fill every other missing member of $G$ with $d_{\min}$. With $c = d_{\min}$, $G$ fails. With $c = d_{\max}$, $G$ passes. No other group changes, so the key of $G$ is in the second answer only. \texttt{MIN} is symmetric.

\emph{\texttt{HAVING SUM}.} By (2), the domain is non-negative and no join multiplies the aggregated rows. Let $m$ be the sum of the materialized members of $G$ and $n$ the number of its missing members, $c$ among them. For $0 \le j \le n$, let $s_j = m + j\,d_{\max} + (n-j)\,d_{\min}$, the sum when $j$ missing members take $d_{\max}$ and the rest take $d_{\min}$. Since $\mathit{GC}$ kept $c$, $s_n > c_0$. By (4), $s_0 \le c_0$. Let $j$ be the least index with $s_{j+1} > c_0$. Then $0 \le j \le n-1$ and $s_j \le c_0$. Fill $j$ of the other missing members with $d_{\max}$ and the remaining $n-1-j$ with $d_{\min}$. With $c = d_{\min}$, the sum is $s_j \le c_0$ and $G$ fails. With $c = d_{\max}$, it is $s_{j+1} > c_0$ and $G$ passes. No other group changes. In the example, $G$ is P5 with $m = 0$, $n = 2$, $d_{\min} = 0$, $d_{\max} = 1$, and $c_0 = 1$, so $j = 1$: with R8 set to 1, R7 decides whether P5 passes.

\emph{\texttt{DISTINCT}.} Since the saturation test kept $c$, some value $v$ of $\mathrm{dom}(A_i)$ is missing from the materialized values of the surviving tuples. By (4), pick $u \neq v$ in $\mathrm{dom}(A_i)$, and fill every other missing cell of $A_i$ with $u$. With $c = v$, $\rho$ outputs $v$. With $c = u$, no tuple outputs $v$. So $v$ is in the first answer only.

\emph{\texttt{TOP-K}.} At least $k$ materialized tuples that certainly survive have values of at least $\tau_k$, and at most $k-1$ have values above $\tau_k$. Fill every other missing cell of $A_i$ with $d_{\min}$. With $c = d_{\min}$, the $k$ tuples with values of at least $\tau_k > d_{\min}$ rank above every tuple containing $t$'s row, so the key of $t$ is not in the answer. With $c = v$ from (4), consider the highest-ranked tuple that contains $t$'s row. Its value is $v > \tau_k$, and every tuple that does not contain $t$'s row has a value of at most $\tau_k$, unless it is one of the at most $k-1$ materialized tuples above $\tau_k$. So at most $k-1$ tuples rank above it, it is among the first $k$, and the key of $t$ is in the answer. Since $v \le b(t)$, this completion also respects the declared bound.
\end{proof}

A slack cell may or may not be necessary. Part~(a) holds either way, since it covers every cell of $S$, so enriching slack costs model calls but never changes the answer.

\subsection{Termination}
\label{app:proof-term}

\begingroup\renewcommand{\thetheorem}{3.2}\renewcommand{\theHtheorem}{restated.3.2}
\begin{proposition}[Termination, restated]
\label{thm:term}
The loop of Section~\ref{sec:arch-overview} ends after at most $\sum_i |\nf_0[A_i]| + 1$ iterations, where $\nf_0[A_i]$ is the first probe result for $A_i$, and it returns $Q[D^*_f]$.
\end{proposition}\endgroup

\begin{proof}
The loop is Algorithm~\ref{alg:farsight}. We first show that, under each of the three allocation rules of Algorithm~\ref{alg:allocate}, every iteration enriches at least one cell while some probe is non-empty. Suppose some $|\nf[A_j]| > 0$. Each rule of Algorithm~\ref{alg:allocate} then gives some attribute with pending cells at least one cell. Proportional: the floored shares of Equation~\ref{eq:allocate} alone can sum to less than $B$ (every floor can be zero when $B$ is small), but the remainder pass hands the leftover $B - \sum_i B_i \geq 1$ to attributes still below their caps, and $A_j$'s cap is positive. Round-robin: it gives one cell at a time to attributes below their caps until $\min(B, \sum_i |\nf[A_i]|) \geq 1$ cells are given. Rate rank: it gives $\min(B, n_i) \geq 1$ cells to one pending attribute, or splits $B \geq 1$ evenly over the pending attributes, the remainder going to the first. The for-loop therefore enriches at least one cell. Each enriched cell is flagged materialized permanently, even when its computed value is a genuine $\NULL$, so the set of missing cells in the referenced virtual attributes strictly shrinks; eventually every probe query returns $\emptyset$ and the loop exits. When every probe is empty, part~(a) of Theorem~\ref{thm:lossless} applies with $S = \emptyset$, and $D^*_f$ of the final state equals that of the initial one, since written cells are reused. So the loop returns $Q[D^*_f]$.
\end{proof}

\paragraph{Per-state minimality.} At every iteration, \system{} enriches only cells $(t, A_i)$ such that $t \in \nf[A_i]$ at the start of the iteration. By part~(b) of Theorem~\ref{thm:lossless}, every such cell is, up to slack, necessary at that state: some completion of the current database makes its value affect $Q[D^*]$. The set of cells enriched across the run is contained in the union of these per-iteration necessity sets, each computed against the state its iteration starts from. This per-state guarantee is the strongest available for an online algorithm: a cell can be necessary mid-run yet redundant in hindsight, when a value enriched later would have settled its group first, so the union is in general incomparable to the necessity filter of any single state.

\end{document}